\documentclass[journal]{IEEEtran}
\usepackage{amsmath,amssymb,amsfonts,amsthm,mathtools,bm,mathrsfs}
\usepackage{graphicx}
\usepackage[caption=false,font=footnotesize]{subfig}
\usepackage{array,multirow,booktabs}
\usepackage{algorithm,algorithmic}
\usepackage{cite,url,xcolor}
\usepackage[hidelinks]{hyperref}
\usepackage{acro}
\allowdisplaybreaks[4]

\newtheorem{lemma}{Lemma}
\newtheorem{proposition}{Proposition}

\newtheorem{remark}{Remark}
\newcounter{problem}
\newcounter{save@equation}
\newcounter{save@problem}
\makeatletter
\newenvironment{problem}
{\setcounter{problem}{\value{save@problem}}%
  \setcounter{save@equation}{\value{equation}}%
  \let\c@equation\c@problem
  \subequations
}
{\endsubequations
  \setcounter{save@problem}{\value{equation}}%
  \setcounter{equation}{\value{save@equation}}%
}

\DeclareAcronym{mimo}{short=MIMO,long=multiple-input multiple-output}
\DeclareAcronym{rof}{short=RoF,long=radio over fiber}
\DeclareAcronym{pmf}{short=PMF,long=polymer microwave fiber}
\DeclareAcronym{snr}{short=SNR,long=signal-to-noise ratio}
\DeclareAcronym{sinr}{short=SINR,long=signal-to-interference-plus-noise ratio}
\DeclareAcronym{rof-gpa}{short=RoF-GPA,long=RoF-based generalized pinching-antenna system}
\DeclareAcronym{ru}{short=RU,long=radio unit}
\DeclareAcronym{cu}{short=CU,long=central unit}
\DeclareAcronym{bu}{short=BU,long=booster unit}
\DeclareAcronym{nu}{short=NC,long=network controller}
\DeclareAcronym{lti}{short=LTI,long=linear time-invariant}
\DeclareAcronym{tdma}{short=TDMA,long=time-division multiple access}
\DeclareAcronym{sdma}{short=SDMA,long=spatial-division multiple access}
\DeclareAcronym{adc}{short=ADC,long=analog-to-digital converter}
\DeclareAcronym{dac}{short=DAC,long=digital-to-analog converter}
\DeclareAcronym{pll}{short=PLL,long=phase-locked loop}
\DeclareAcronym{pa}{short=PA,long=power amplifier}
\DeclareAcronym{iid}{short=IID, long=independently and identically distributed}
\DeclareAcronym{nusw}{short=NUSW, long=non-uniform spherical wave}
\DeclareAcronym{awgn}{short=AWGN, long=additive white Gaussian noise}
\DeclareAcronym{bs}{short=BS, long=base station}
\DeclareAcronym{se}{short=SE, long=spectral efficiency}
\DeclareAcronym{wrt}{short=w.r.t., long=with respect to}
\DeclareAcronym{mrt}{short=MRT, long=maximum-ratio transmission}
\DeclareAcronym{wmmse}{short=WMMSE, long=weighted minimum mean-square error}
\DeclareAcronym{zf}{short=ZF, long=zero forcing}
\DeclareAcronym{ao}{short=AO, long=alternating optimization}
\DeclareAcronym{mse}{short=MSE, long=mean squared error}
\DeclareAcronym{mmse}{short=MMSE, long=minimum mean squared error}
\DeclareAcronym{dof}{short = {DoF}, long = {degree of freedom}, short-plural-form = {DoFs}, long-plural-form = {degrees of freedom}}
\DeclareAcronym{ma}{short=MA, long={movable antenna}}
\DeclareAcronym{fas}{short=FAS, long={fluid antenna system}}
\DeclareAcronym{ra}{short=RA, long={rotatable antenna}}
\DeclareAcronym{pass}{short=PASS, long={pinching-antenna system}}
\DeclareAcronym{los}{short=LoS, long={line-of-sight}}
\DeclareAcronym{lcx}{short=LCX, long={leaky coaxial cable}}
\DeclareAcronym{iar}{short=IAR, long={inter-antenna radiation}}
\DeclareAcronym{apu}{short=APU, long={antenna processing unit}}
\DeclareAcronym{rs}{short=RS, long={radio stripe}}
\DeclareAcronym{dma}{short=DMA, long={dynamic metasurface}}
\DeclareAcronym{thz}{short=THz, long={terahertz}}
\DeclareAcronym{rf}{short=RF, long=radio-frequency}
\DeclareAcronym{cscg}{short=CSCG, long={circularly symmetric complex Gaussian}}
\DeclareAcronym{dc}{short=DC,long=direct current}
\DeclareAcronym{ofdma}{short=OFDMA, long=orthogonal frequency-division multiple access}
\DeclareAcronym{ptfe}{short=PTFE, long=polytetrafluoroethylene}

\begin{document}
\title{Generalized Pinching-Antenna Systems: \\
A Radio-over-Fiber (RoF)-Inspired Framework}
\author{Hao Jiang, Chongjun Ouyang, Yuanwei Liu,~\IEEEmembership{Fellow,~IEEE},
and Zhiguo Ding,~\IEEEmembership{Fellow,~IEEE} \vspace{-3em}

\thanks{H. Jiang and Y. Liu are with the Department of Electrical and Computer Engineering, The University of Hong Kong, Hong Kong (email: \{jeremyhj; yuanwei\}@hku.hk). 
C. Ouyang is with the School of Electronic Engineering and Computer Science, Queen Mary University of London, London E1 4NS, U.K. (email: c.ouyang@qmul.ac.uk).
Z. Ding is with the School of Electrical and Electronic Engineering, Nanyang Technological University, Singapore (email: zhiguo.ding@ntu.edu.sg).
}
}
\maketitle

\begin{abstract}
This paper investigates a radio-over-fiber (RoF)-based realization of generalized pinching-antenna systems (RoF-GPA) to enable implementation of pinching antennas in high-frequency bands such as the D-band (110--170 GHz).
In particular, pinching antennas can create or reconfigure line-of-sight (LoS) links, which is especially beneficial in these high-frequency bands, where LoS propagation often dominates.
Nevertheless, conventional dielectric-based pinching-antenna systems can suffer from severe attenuation when passively conveying high-frequency signals along waveguides, making it challenging to exploit the abundant bandwidth in these bands.
To address this challenge, RoF-GPAs utilize polymer microwave fibers (PMFs) to carry high-frequency signals over long distances, along which sequentially connected radio units (RUs) and booster units (BUs) can amplify and forward signals.
Building on this hardware, large-scale reconfigurability is achieved by selecting an RU to radiate signals at a desired position.
For the single-PMF scenario, a closed-form RU-selection policy is derived for the single-user case, while time-division multiple access (TDMA) is adopted for the multi-user case, where optimal RU selection is followed by water-filling power allocation.
For the multi-PMF scenario, Dinkelbach's method combined with maximum-ratio transmission (MRT) is leveraged to maximize the spectral efficiency (SE) for the single-user case.
When multiple users are served, a weighted minimum mean-square error (WMMSE)-based optimization framework is developed to maximize sum SE, while a zero-forcing (ZF)-based method is also devised to lower computational complexity.
Our results show that: i) The proposed RoF-GPA can outperform the conventional fixed-antenna baselines for high-frequency transmission; ii) the RU closest to the user is not necessarily optimal; and iii) the proposed WMMSE- and ZF-based methods effectively improve the sum SE with different computational complexities. 

\end{abstract}

\section{Introduction}\label{sect:introduction}
Over the past decade, \ac{mimo} technology has driven the evolution of wireless communication networks, offering array gain, diversity gain, and spatial multiplexing gain.
Nevertheless, the promised performance of \ac{mimo} is limited by wireless propagation conditions, and unfavorable conditions have traditionally been treated as given and uncontrollable \cite{liu2026survey}.
Consequently, conventional \ac{mimo} technology has to resort to additional resources to compensate for these conditions, reducing resource efficiency. 

To boost resource efficiency in \ac{mimo}, reconfigurable antennas have been proposed, which are represented by \acp{ma} \cite{zhu2024movable} and \acp{fas} \cite{new2025tutorial}.
The common idea behind these reconfigurable antennas is to judiciously reshape the effective wireless channels to facilitate transmissions.
However, these reconfigurable antennas typically support wavelength-scale channel reconfiguration, making it difficult to mitigate large-scale path loss and blockages \cite{liu2026survey, liu2026tut}.
Recently, \acp{pass} have been proposed by NTT DOCOMO \cite{fukuda2022pinching} to enable large-scale channel reconfiguration.
According to \cite{yang2026pass} and \cite{ding2025flexible}, \acp{pass} adopt long dielectric waveguides and small pinching particles to guide signals over long distances and radiate them into free space, respectively.
The waveguides typically extend for tens of meters, thus enabling large-scale channel reconfigurability, including path loss mitigation or even \ac{los} link creation \cite{ding2025flexible}.
Because of these features, \acp{pass} have spurred great interest in academia and have been examined across a wide spectrum of use cases; we refer to \cite{liu2026survey} and the references therein.

Since the key principle of \ac{pass}, i.e., large-scale channel reconfigurability, does not rely on one specific hardware realization, the concept of generalized pinching antennas has been proposed \cite{xu2026generalized}.
By leveraging additional hardware components, generalized pinching antennas serve versatile functions across various application scenarios \cite{xu2026generalized_radio}.
More specifically, the authors of \cite{wang2026generalized} investigated \ac{lcx}-based pinching antennas, in which guided signals are radiated into free space at predetermined fixed slots.
Different from dielectric material-based pinching antennas, this \ac{lcx}-based implementation is suitable for sub-6 GHz bands and is well supported by current real-world deployments.
Furthermore, the authors of \cite{wang2026leaky} introduced a dual-port feeding architecture to these single-port \ac{lcx} systems, providing additional optimization \acp{dof}.
In parallel, the authors of \cite{xu2026generalized_radio} considered \ac{rs}-based realizations, which use active \acp{apu} instead of passive dielectric structures to radiate signals.
Consequently, higher multiplexing and interference-management \acp{dof} are achieved compared to conventional \ac{pass} architectures.
Based on this \ac{rs}-based hardware, both uplink and downlink designs were proposed in \cite{xu2026generalized_radio}.
Recently, the authors of \cite{shan2026dynamic} introduced a \ac{dma}-based architecture for generalized pinching antennas, in which the radiation coefficients of the activated elements are incorporated as additional optimization variables, together with antenna location selection and digital precoding.
This \ac{dma}-based design facilitates coherent signal combining and inter-user interference suppression by adjusting radiation coefficients at fixed antenna locations. 
This approach is especially advantageous when the number of available candidate locations is limited.

In future communication networks, \ac{thz} bands, such as the D-band (110 to 170 GHz), are expected to play an important role by supporting ultra-high data rates, providing abundant bandwidth, and boosting sensing resolution \cite{jiang2024terahertz, wang2023on, kong2026radio}.
Against this background, \ac{pass} is a natural fit for transmissions in these bands, owing to the dominance of \ac{los} components.
More specifically, \acp{pass} can reconfigure \ac{los} links by shortening existing links or creating new ones via large-scale reconfigurability~\cite{liu2026tut}.
However, conventional dielectric-based \acp{pass} are difficult to extend to these bands, since in-waveguide propagation loss accumulates with distance and can be substantial at such high frequencies.
For instance, propagation losses of about 4.8~dB/m at 135~GHz and 10~dB/m at 160~GHz were measured for \ac{ptfe} and high-density polyethylene waveguides, respectively~\cite{li2023transmission, geiger2020multimodal}.
Consequently, these challenges motivate further advances in generalized pinching antennas to support transmissions in \ac{thz} bands.
To bridge this gap, we investigate a \ac{rof-gpa} that supports PASS operation in these bands.
This implementation employs the cascaded \ac{pmf} architecture described in \cite{kong2026radio}, in which one \ac{pmf} functions similarly to a waveguide in conventional \acp{pass} and the candidate \ac{ru} can be selected for signal radiation into free space.
\acp{pmf} guide \ac{thz} RF signals between cascaded \acp{ru} and \acp{bu}, which are used to overcome severe attenuation in high-frequency bands via amplification and forwarding \cite{kong2026radio}. 
Consequently, this \ac{rof-gpa} architecture supports \ac{thz} transmissions, and the feasibility of D-band transmission over a $1$-m \ac{pmf} link has been experimentally demonstrated in \cite{strombeck2023beyond}.
Moreover, by selecting the radiating \ac{ru}, the \ac{rof-gpa} integrates guided propagation with selectable radiation locations to enable large-scale channel reconfiguration, which is consistent with the idea of generalized pinching antennas.
Existing studies have investigated uplink positioning \cite{kong2026radio} and hardware-aware waveform simulation of cascaded radio stripes \cite{schepens2026simulator}.
Building on these studies, this work investigates a downlink \ac{rof-gpa} system to harness the benefits of large-scale channel reconfigurability in \ac{thz} bands.
The main contributions of this work are summarized as follows:
\begin{itemize}
    \item We develop a downlink transmission framework for \ac{rof-gpa}, where both single- and multiple-\ac{pmf} scenarios are considered.
    In particular, we propose a received-signal model that characterizes both the cascaded feeding-path gain and accumulated \ac{pa} noise.
    This model demonstrates how \ac{ru} selection simultaneously reconfigures the effective channels and noise powers.

    \item For a single-user single-\ac{pmf} scenario, we derive a closed-form optimal solution for \ac{ru} selection.
    The analysis reveals that the closest \ac{ru} is not necessarily optimal, owing to the combined effects of
    free-space propagation loss, cascaded feeding-path gain, and accumulated \ac{pa} noise.
    For a multiple-user single-\ac{pmf} case, we adopt \ac{tdma} to eliminate inter-user interference and obtain the globally optimal solution for \ac{se} maximization.

    \item For a single-user multi-\ac{pmf} scenario, we establish the optimality of \ac{mrt} for any fixed
    \ac{ru} selection, and use Dinkelbach's method to address the remaining \ac{ru}-selection problem with global optimality.  
    For a multi-user multi-\ac{pmf} case, we develop a \ac{wmmse}-based algorithm to jointly design the beamforming matrix and \ac{ru} selection.
    By sacrificing \ac{se} performance, we further develop a \ac{zf}-based method to reduce computational complexity.

    \item We present numerical results to verify the analytical solutions and demonstrate the performance advantages of \ac{rof-gpa} and the effectiveness of the proposed algorithms.
    Our results demonstrate that i)~\ac{rof-gpa} can achieve higher \ac{se} than conventional \ac{mimo} at the same total output signal power, particularly over larger service areas, and ii)~the \ac{wmmse}-based method achieves a higher sum \ac{se} than its \ac{zf} counterpart when the number of users is large, at the cost of higher computational complexity.
\end{itemize}

\emph{Organization:} The remainder of this paper is organized as follows: 
Section~\ref{sect:fundamentals} presents the hardware and signal models.
Sections~\ref{sect:single} and~\ref{sect:multiple} present optimization frameworks for single- and multiple-\ac{pmf} configurations, respectively.
Section~\ref{sect:results} presents numerical results, and Section~\ref{sect:conclusions} concludes the paper.

\emph{Notations:} Italic, boldface lowercase, and boldface uppercase letters denote scalars, vectors, and matrices, respectively.
$\mathbb{C}^{M\times N}$ and $\mathbb{R}^{M\times N}$ denote complex and real matrix spaces, while $\mathbb{Z}$ denotes the integers.
$(\cdot)^{\mathsf{T}}$, $(\cdot)^{\mathsf{H}}$, $(\cdot)^*$, $(\cdot)^{-1}$, and $(\cdot)^\dagger$ denote transpose, conjugate transpose, conjugation, inversion, and the Moore--Penrose pseudoinverse, respectively.
$[\cdot]_{i,:}$, $[\cdot]_{:,j}$, and $[\cdot]_{i,j}$ denote the $i$-th row, $j$-th column, and $(i,j)$-th entry of a matrix, respectively.
$\mathrm{j}=\sqrt{-1}$ and $\mathrm{e}$ denote the imaginary unit and Euler's number, respectively.
$\mathbb{E}[\cdot]$, $\Re\{\cdot\}$, and $\Im\{\cdot\}$ denote expectation, the real part, and the imaginary part, respectively.
$\mathcal{CN}(\mu,\sigma^2)$ denotes the complex Gaussian distribution with mean $\mu$ and variance $\sigma^2$.
$\|\cdot\|$, $\|\cdot\|_{\mathrm{F}}$, and $|\cdot|$ denote the $L_2$ norm, the Frobenius norm, and the absolute value, respectively.
$\mathrm{round}\{\cdot\}$ and $\mathcal{O}(\cdot)$ denote rounding to the nearest integer and Big-O notation, respectively.

\begin{figure*}[t]
    \centering
    \includegraphics[width=0.6\linewidth]{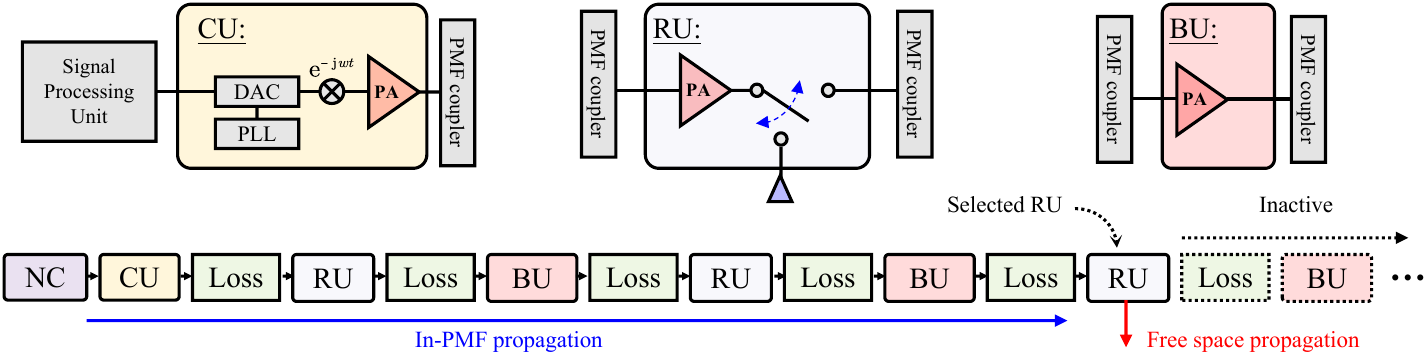}
    \caption{Illustration of the \ac{rof-gpa} architecture, the main hardware components, and the signal propagation path.}
    \label{fig:illustration_of_pmf}
\end{figure*}

\section{Fundamentals of RoF-GPAs}\label{sect:fundamentals}
In this section, we first introduce the hardware and channel models of \acp{rof-gpa}.

\subsection{Hardware of an RoF-GPA} 
According to \cite{kong2026radio} and \cite{van2026distributed}, the \ac{rof-gpa} architecture comprises four functional blocks, namely \acp{ru}, \acp{bu}, \acp{cu}, and a \ac{nu}.
As illustrated in Fig.~\ref{fig:illustration_of_pmf}, for each \ac{pmf}, multiple \acp{ru} and \acp{bu} are deployed for signal radiation and boosting, while one \ac{cu} connected to the \ac{nu} is used for controlling all the \acp{ru} and \acp{bu} of the entire \ac{pmf}.
Thus, by analogy, one \ac{pmf} functions as one waveguide in classic \ac{pass} implementations, while the \acp{ru} can be seen as predefined radiation positions.
The functions and hardware of these components are described below:
\begin{itemize}
\item \textbf{\ac{ru}:} \acp{ru} are mounted along the \acp{pmf} and used to exchange signals between \ac{pmf} and free space.
As shown in Fig.~\ref{fig:illustration_of_pmf}, an \ac{ru} contains antennas, \acp{pa}, \ac{pmf} couplers, and a switching circuit. 
Based on this hardware, the \ac{ru} can either radiate an in-\ac{pmf} signal to free space or amplify and forward it along the \ac{pmf}. 

\item \textbf{\ac{bu}}: \acp{bu} are installed between adjacent \acp{ru} to compensate for signal attenuation on the \ac{pmf}. 
According to Fig.~\ref{fig:illustration_of_pmf}, a \ac{bu} extracts the guided signal via a \ac{pmf} coupler, amplifies it via a \ac{pa}, and injects it back into the \ac{pmf}.

\item \textbf{\ac{cu}}: As both the local controller and the feeder of the entire \ac{pmf}, a \ac{cu} is positioned at the endpoint of the \ac{pmf}; see Fig.~\ref{fig:illustration_of_pmf}.
Each \ac{cu} is equipped with a digital signal processor, \acp{adc}/\acp{dac}, mixers, \acp{pll}, \acp{pa}, and \ac{pmf} couplers. 
Since only analog waveforms can propagate inside a \ac{pmf}, the \ac{cu} converts digital signals to analog \ac{rf} signals and then feeds them into the corresponding \ac{pmf}.
Moreover, the \ac{cu} controls the operating status of the \acp{ru}.

\item \textbf{\ac{nu}}: Different from \acp{cu}, the \ac{nu} is the central controller for the entire \ac{rof-gpa} system.
In particular, it connects to all \acp{cu} and coordinates their operating status. 
\end{itemize}
Following the linear-\ac{pa} model in \cite{kong2026radio}, we adopt the following assumptions:
i)~All the passive signal-path components can be modeled as \ac{lti} systems; ii)~all \acp{pa} are modeled as linear memoryless amplifiers; and iii)~the noise contributions newly introduced by distinct \acp{pa} are mutually independent and independent of the transmitted signals.

\subsection{In-PMF Channel Model}
In this subsection, the in-\ac{pmf} channel model is described, which characterizes the signal propagation along the \ac{pmf}.
We note that when an \ac{ru} on a given \ac{pmf} is selected for signal radiation, the preceding \acp{ru} amplify and forward the signal, while the subsequent \acp{ru} remain inactive, which has been illustrated in Fig.~\ref{fig:illustration_of_pmf}.
Hereafter, \ac{ru} selection refers to selecting an \ac{ru} to radiate the signal. 
During propagation inside a \ac{pmf}, input signals undergo successive amplification and accumulate \ac{pa} noise.
Let $M$ be the total number of the \acp{pmf} indexed by $m\in \mathcal{M} \triangleq \{1, \ldots, M\}$ and $N$ be the total number of \acp{ru} per \ac{pmf} indexed by $n \in \mathcal{N} \triangleq \{1, \ldots, N\}$.
The \acp{ru} are indexed along the feeding direction, while the \acp{pmf} are indexed in increasing order of their $y$-coordinates.
One \ac{bu} is mounted between adjacent \acp{ru} and no \ac{bu} between the \ac{cu} and the first \ac{ru}.
When the $n$-th \ac{ru} of the $m$-th \ac{pmf} is selected, the signal at its transmit-\ac{pa} output can be expressed as follows:
\begin{align}
    s_{m,n}\left[ t \right] =A_{m,n}x_m\left[ t \right] +z_{m,n}\left[ t \right], \label{eq:signal_model_for_mn}
\end{align}
where $t$ denotes the discrete-time sample index, $x_m[t]$ is the complex baseband input to the $m$-th \ac{cu} \ac{pa}, $A_{m,n}$ denotes the cascaded feeding-path gain, i.e., from this input to the output of the selected \ac{ru}, and $z_{m,n}[t]$ denotes the accumulated \ac{pa} noise.
In what follows, we refer to ``the $n$-th \ac{ru} of the $m$-th \ac{pmf}'' as ``the $(m,n)$-th \ac{ru}'' for simplicity.
In \eqref{eq:signal_model_for_mn}, the cascaded feeding-path gain $A_{m,n} \in \mathbb{C}$ represents the overall scaling effects of the \ac{cu}, the \acp{ru} indexed from $1$ to $n$, the intervening \acp{bu}, and the connecting \ac{pmf} segments.
We assume that the \acp{pa} inside all \acp{cu}, \acp{ru}, and \acp{bu} have a common linear amplitude gain $G > 0$ and all \ac{pmf} segments, i.e., the transmission lines connecting two adjacent components, have a single-tap response $H \in \mathbb{C}$, which includes the associated passive component losses.
Hence, the cascaded feeding-path gain $A_{m,n}$ can be expressed as follows:
\begin{align}
    A_{m,n}=G^{2n}H^{2n-1}.
\end{align}
When the $(m,n)$-th \ac{ru} is selected, the feeding path comprises one \ac{cu}, $n$ \acp{ru}, and $(n-1)$ \acp{bu}, corresponding to $2n$ \acp{pa} and $(2n-1)$ \ac{pmf} segments before radiation into free space.
Next, we characterize the noise introduced by the \acp{pa} of the \ac{pmf}.
Similar to the desired signal, noise introduced by each \ac{pa} propagates through the subsequent feeding stages.
We assume each \ac{pa} introduces additive, zero-mean \ac{cscg} noise.
Accordingly, the variance of the accumulated \ac{pa} noise at the $(m,n)$-th \ac{ru} can be computed by $\mathbb{E} [ \left| z_{m,n}\left[ t \right] \right|^2 ] =\sigma ^2\sum\nolimits_{i=0}^{2n-1}{\left| GH \right|^{2i}}$, where $\sigma^2$ denotes the common per-\ac{pa} variance.
Therefore, the distribution of the accumulated \ac{pa} noise at the $(m,n)$-th \ac{ru} can be expressed as $z_{m,n}\left[t\right] \sim \mathcal{C}\mathcal{N}\left(0,\psi_{m, n}^2\right)$, where the accumulated \ac{pa}-noise variance is given by
\begin{align}
    \psi_{m,n}^2 =\begin{cases}
	2n\sigma ^2,&		\mathrm{if}~\left| GH \right|=1,\\
	\frac{\sigma ^2\left( 1-\left| GH \right|^{4n} \right)}{1-\left| GH \right|^2},&		\mathrm{otherwise}.\\
\end{cases} \label{eq:pa_noise}
\end{align}
Since the \acp{pmf} are assumed to have the same parameters $G$, $H$, and $\sigma^2$, the accumulated noise variance is independent of $m$. 
Hence, we use $\psi_{m,n}^2=\psi_n^2$ for brevity.
\begin{remark}
    \emph{\emph{(Frequency-Selective Extension):}
    In this work, we adopt the narrowband case of the \ac{pmf} model in \cite{kong2026radio}.
    In frequency-selective scenarios, $H$ has to be replaced by a multi-tap impulse response, and the signal propagation is characterized by convolution. 
    To keep the analysis tractable, we defer this extension to future work.}
\end{remark}

\subsection{Free-Space Channel Model}
Due to such large apertures and high carrier frequencies, we adopt a \ac{nusw} \ac{los} channel model \cite{xu2026generalized}.
Let $\eta \triangleq \lambda^2/(4 \pi)^2$ with $\lambda$ being the wavelength of the carrier frequency. 
The free-space channel coefficient from the $(m,n)$-th \ac{ru} located at $\mathbf{p}_{m,n}\triangleq[x_{m,n}, y_{m,n }, z_{m,n}]^{\mathsf{T}} \in \mathbb{R}^{3 \times 1}$ to the $k$-th single-antenna user located at $\mathbf{r}_{k}\triangleq[r_{x,k}, r_{y, k}, r_{z, k}]^{\mathsf{T}} \in \mathbb{R}^{3 \times 1}$ can be expressed as follows:
\begin{align}
    h_{m,n,k}(\mathbf{p}_{m,n},\mathbf{r}_k)\triangleq \frac{\sqrt{\eta}\mathrm{e}^{-\mathrm{j}k_0\left\| \mathbf{p}_{m,n}-\mathbf{r}_k \right\|}}{\left\| \mathbf{p}_{m,n}-\mathbf{r}_k \right\|}, \label{eq:free_space_channel_mn}
\end{align}
where $k_0 \triangleq 2 \pi / \lambda$, $k \in \mathcal{K} \triangleq\{1, \ldots, K\}$, and $K$ denotes the total number of users.
Let $\mathbf{b}_{m} \triangleq [b_{m,1},\ldots,b_{m,N}]^{\mathsf{T}} \in \{0,1\}^{N}$ denote the \ac{ru} selection vector for the $m$-th \ac{pmf}.
If $b_{m,n}=1$, the $(m,n)$-th \ac{ru} is selected for signal radiation, while the preceding \acp{ru} act as amplifiers and the subsequent \acp{ru} remain inactive.
The \acp{cu} are assumed to be synchronized in time and phase.
By using $h_{m,n,k}$ as the shorthand for $h_{m,n,k}(\mathbf{p}_{m,n},\mathbf{r}_k)$, the received signal at the $k$-th user can be expressed as follows:
\begin{align}
    y_k\left[t\right] &=\sum\nolimits_{m=1}^M\sum\nolimits_{n=1}^N b_{m,n}h_{m,n,k}A_{m,n}x_m\left[t\right] \notag \\
    &\quad+\sum\nolimits_{m=1}^M\sum\nolimits_{n=1}^N b_{m,n}h_{m,n,k}z_{m,n}\left[t\right] +u_k\left[t\right], \label{eq:recived_signal_user_k}
\end{align}
where $u_k[t] \sim \mathcal{CN}(0, \sigma_{k}^2)$ denotes the \ac{awgn} at the $k$-th user, and $\sigma_{k}^2$ is the receiver-noise variance.
We assume that the receiver noise is independent of the \ac{pa} noise and the transmitted signals.
In the following, we assume identical receiver-noise variances, i.e., $\sigma_{k}^2=\sigma_{\mathrm{u}}^2>0$, $\forall k\in\mathcal{K}$.
Furthermore, we define the effective noise as $\tilde{z}_{k}[t]\triangleq \sum\nolimits_{m=1}^M\sum\nolimits_{n=1}^N b_{m,n}h_{m,n,k}z_{m,n}[t]+u_k[t]$, whose variance is given by $\mathbb{E} [ \left| \tilde{z}_k[t] \right|^2 ] =\sigma_{\mathrm{u}}^{2}+\sum\nolimits_{m=1}^M{\sum\nolimits_{n=1}^N{b_{m,n}\left| h_{m,n,k} \right|^2\psi _{n}^{2}}}$.
The accumulated noises at different \acp{ru} on the same \ac{pmf} share upstream noise sources and need not be independent.
\begin{remark}
    \emph{\emph{(Optimization Variable for \ac{rof-gpa})}
    According to \eqref{eq:recived_signal_user_k}, optimizing the \ac{ru} selection vector $\mathbf{b}_{m}$, $\forall m$, can change the effective channel.
    Simultaneously, $\mathbf{b}_{m}$ also alters the effective noise by changing the accumulated \ac{pa}-noise contribution. 
    We note that the optimization of \ac{rof-gpa} is different from that of conventional \acp{pass}. 
    For conventional \acp{pass}, repositioning pinching antennas affects both the in-waveguide and free-space propagation losses.
    By contrast, for \acp{rof-gpa}, selecting a radiating \ac{ru} also determines how many amplifiers the signal passes through and, consequently, how much amplifier noise accumulates along the feeding path.
    Thus, even when the amplifiers fully compensate for the in-\ac{pmf} loss, the closest \ac{ru} is not necessarily optimal, which will be elaborated later.
    }
\end{remark}

\section{Using a Single PMF} \label{sect:single}
\begin{figure}
    \centering
    \includegraphics[width=0.8\linewidth]{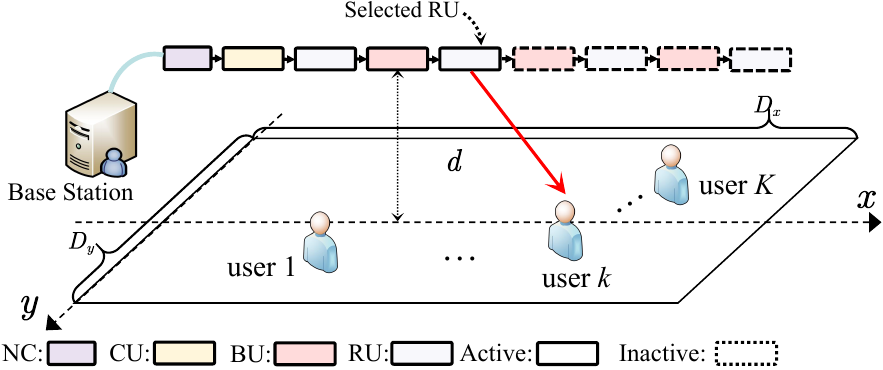}
    \caption{Illustration of the single-PMF scenario.}
    \label{fig:single_pmf}
\end{figure}
In this section, we consider the single-\ac{pmf} scenario in Fig.~\ref{fig:single_pmf}.
The coordinate origin is set at the projection of the first \ac{ru} onto the $XOY$ plane.
The service area is given by $D_x \times D_y$, where $D_x$ and $D_y$ are side lengths along the $x$ and $y$-axes, respectively.
The entire \ac{pmf} is placed parallel to the $x$-axis and parallel to the $XOY$ plane at a height of $d$.
Hence, $y_n = 0$ and $z_n=d$, $\forall n$.
We assume that the \acp{ru} are uniformly distributed along $D_x$. 
The users are located within the service area and on the $XOY$ plane, i.e., $r_{z,k} = 0$, $\forall k $. 
For notational simplicity, we omit the \ac{pmf} index, i.e., $m$, in this single-\ac{pmf} scenario.
Building on the above, we first consider the single-user case and derive a closed-form \ac{ru}-selection policy to gain insight into the \ac{rof-gpa} system.
Subsequently, we extend the analysis to the multi-user case, where \ac{tdma} is adopted for user multiplexing.

\subsection{Single-User Single-\ac{pmf} (SS) Case} \label{sect:single_user_ss_case}
As $K=1$, we also drop the user index $k$ for notational simplicity.
Throughout this paper, $P>0$ denotes the total average signal power budget at the \ac{pa} inputs of all \acp{cu}.
In the SS case, we set $\mathbb{E}[|x[t]|^2]=P$ and optimize only the \ac{ru} selection.
In this case, the received signal is given by
\begin{align}
    y\left[t\right] &=\sum\nolimits_{n=1}^N b_nh_nA_nx\left[t\right] +\sum\nolimits_{n=1}^N b_nh_nz_n\left[t\right]+u\left[t\right]. \notag
\end{align}
Define $\Delta_{yz}^2\triangleq r_y^2+d^2$.
When the $n$-th \ac{ru} is selected, the \ac{snr} is given by 
\begin{align}
    \gamma^{(\mathrm{SS})}(n)&=\frac{P|A_n|^2}{\psi _{n}^{2}+\frac{\sigma _{\mathrm{u}}^{2}}{\eta}\left\| \mathbf{p}_n-\mathbf{r} \right\| ^2} \notag\\
    &\hspace{-2em}=\frac{P|A_n|^2}{\psi _{n}^{2}+\frac{\sigma _{\mathrm{u}}^{2}}{\eta}\left( \left( x_1+(n-1)\Delta _{\mathrm{ru}}-r_x \right) ^2+\Delta _{yz}^{2} \right)},
    \label{eq:snr_ss_single_user_2}
\end{align}
which follows from the fact that $x_n = x_1 + (n-1)\Delta_{\mathrm{\mathrm{ru}}}$, with $x_1$ being the $x$-coordinate of the first \ac{ru} and $\Delta_{\mathrm{ru}} \triangleq D_x/(N-1)$ denoting the distance between two adjacent \acp{ru}.
The resulting \ac{se} is given by $R^{(\mathrm{SS})}(n) = \log_2 (1+\gamma^{\mathrm{(SS)}}(n))$ measured in $\mathrm{bit/s/Hz}$.
To maximize \ac{se} for a finite power budget, the optimization problem can be formulated as follows:
\begin{problem}\label{pb:1} 
    \begin{alignat}{2}
      n^\star = \arg \max \nolimits_{n\in \mathcal{N}} R^{(\mathrm{SS})}(n). \label{pb:ss_ru}
    \end{alignat}
\end{problem}  
To identify the optimal \ac{ru} index $n^\star$, we consider two cases: i)~$|GH|=1$ for a special case where the \ac{pa} gains just compensate for in-\ac{pmf} loss, and ii)~$|GH|\neq1$ for general cases.

\subsubsection{Case I \texorpdfstring{$|GH|=1$}{|GH|=1}} In this case, we have $\psi_n^2 = 2n\sigma ^2$ and $|A_n|^2=|G|^2$.
Since $\log_2$ is monotonic, maximizing the \ac{se} is equivalent to maximizing the \ac{snr} in \eqref{eq:snr_ss_single_user_2}.
With some straightforward algebraic manipulation, problem \eqref{pb:ss_ru} can be derived as follows:
\begin{align}
    n^{\star}=\arg\min\nolimits_{n\in\mathcal{N}}\left[n-\left(1+\frac{r_x-x_1}{\Delta_{\mathrm{ru}}}-\frac{\eta\sigma^2}{\sigma_{\mathrm{u}}^2\Delta_{\mathrm{ru}}^2}\right)\right]^2.
\end{align}
Since $n\in \mathcal{N}$, the closed-form optimal \ac{ru} index is given by 
\begin{align}
    n^{\star}\triangleq \begin{cases}
	1,&		r_x<U_{\mathrm{low}},\\
	\mathrm{round}\left\{ 1+\frac{r_x-x_1}{\Delta _{\mathrm{ru}}}-\frac{\eta \sigma ^2}{\sigma _{\mathrm{u}}^{2}\Delta _{\mathrm{ru}}^{2}} \right\} ,&		U_{\mathrm{low}}\le r_x\le U_{\mathrm{upp}},\\
	N,&		r_x>U_{\mathrm{upp}},\\
\end{cases} \notag
\end{align}
where $U_{\mathrm{low}}\triangleq x_1+\frac{\eta \sigma^2}{\sigma_{\mathrm{u}}^2\Delta_{\mathrm{ru}}}$
and $U_{\mathrm{upp}}\triangleq x_N+\frac{\eta\sigma^2} {\sigma_{\mathrm{u}}^2\Delta_{\mathrm{ru}}}$.

\subsubsection{Case II \texorpdfstring{$|GH|\neq1$}{|GH| not equal to 1}}
For this general case, the following lemma provides a closed-form solution to problem \eqref{pb:ss_ru}:
\begin{lemma} \label{lemma:ss}
    Define $I^{(\mathrm{SS)}}\triangleq q^2+\frac{(q^2-1) \left( q+1 \right) \eta \sigma ^2}{\sigma _{\mathrm{u}}^{2}\Delta _{\mathrm{ru}}^{2}}-\frac{( q^2-1)^2 \Delta_{yz}^{2}}{\Delta _{\mathrm{ru}}^{2}}$, where $q\triangleq \left| GH \right|^2>0$.
    If $I^{(\mathrm{SS)}}\leq 0$, the optimal \ac{ru} is given by
    \begin{align}
        n^{\star}=\begin{cases}
        	1,&		0<q<1,\\
        	N,&		q>1.\\
        \end{cases}
    \end{align}
    Otherwise, the optimal \ac{ru} is given by
    \begin{align}
        n^{\star}=\begin{cases}
	\mathrm{arg}\max _{n\in \left\{ 1,n_{\mathrm{c}} \right\}}\gamma^{\left( \mathrm{SS} \right)}(n),&		0<q<1,\\
	\mathrm{arg}\max _{n\in \left\{ n_{\mathrm{c}},N \right\}}\gamma^{\left( \mathrm{SS} \right)}(n),&		q>1,\\
\end{cases}
    \end{align}
    where we define
    \begin{align}
        n_{\mathrm{c}}\triangleq \min \left\{ N,\max \left\{ 1,\left\lceil 1+\frac{r_x-x_1}{\Delta_{\mathrm{ru}}}+\frac{1-\sqrt{I^{(\mathrm{SS})}}}{q^2-1} \right\rceil \right\} \right\}. \notag
    \end{align}
\end{lemma}
\begin{proof}
See Appendix \ref{appendix:lemma_1}.
\end{proof}
\begin{remark}
    \emph{\emph{(Closest Is Not Necessarily Best)}
Based on the above analysis, the \ac{ru} closest to the user is not necessarily optimal, since \ac{ru} selection alters both the propagation distance and the accumulated \ac{pa} noise.
More specifically, selecting the $(n+1)$-th \ac{ru} rather than the $n$-th \ac{ru} improves the \ac{snr}, i.e., $\gamma^{\mathrm{(SS)}}(n+1) > \gamma^{\mathrm{(SS)}}(n)$ if and only if:
\begin{equation}
    |GH|^4\|\mathbf{p}_n-\mathbf{r}\|^2
    -\|\mathbf{p}_{n+1}-\mathbf{r}\|^2
    >
    \frac{\eta\sigma^2(1+|GH|^{2})}{\sigma_{\mathrm{u}}^{2}},
\end{equation}
where $n\in\{1,\ldots,N-1\}$.
For $|GH|^2=1$, the cascaded feeding-path power gain $|A_n|^2$ is unchanged across all \acp{ru} whereas the accumulated \ac{pa} noise variance $\psi_n^2=2n\sigma^2$ increases.
Therefore, when the increase in accumulated \ac{pa} noise outweighs the benefit of the propagation-distance reduction, the \ac{ru} closest to the user is not the optimal choice.
For $0<|GH|^2<1$, an additional signal-power attenuation is introduced, making \acp{ru} closer to the \ac{cu} more favorable.
For $|GH|^2>1$, the signal strength is amplified, potentially making \acp{ru} farther from the \ac{cu} more promising.}
\end{remark}

\subsection{Multi-User Single-\ac{pmf} (MS) Case}
As a single \ac{pmf} is used, we consider a \ac{tdma} protocol, where the $K$ users are scheduled in time slots of equal duration. 
As there is no inter-user interference, the received signal at the $k$-th user is given by
\begin{align}
    y_k[t]&=\sum\nolimits_{n=1}^N b_{n,k}h_{n,k}A_nx_k[t] \notag\\
    &\quad+\sum\nolimits_{n=1}^N b_{n,k}h_{n,k}z_n[t]+u_k[t],
\end{align}
where $x_k[t]$ is the intended signal for the $k$-th user.
Recall that $b_{n,k}=1$ indicates that the $n$-th \ac{ru} is selected for signal radiation in the $k$-th time slot.
Let $P_k\triangleq\mathbb{E}[|x_k[t]|^2]$ denote the average signal power at the \ac{pa} input of the \ac{cu} in the $k$-th time slot, $\forall k\in\mathcal K$.
Since the time slots have equal duration, the average input signal power over a \ac{tdma} frame satisfies $\frac{1}{K}\sum\nolimits_{k=1}^K P_k\le P$.
Thus, the received \ac{snr} for the $k$-th time slot can be expressed as follows:
\begin{align}
    \gamma _{k}^{(\mathrm{MS)}}(n_k)=\frac{P_k|A_{n_k}|^2}{\psi _{n_k}^{2}+\frac{\sigma _{\mathrm{u}}^{2}}{\eta}\left\| \mathbf{p}_{n_k}-\mathbf{r}_k \right\| ^2},
\end{align}
where $n_k\triangleq \sum_{n=1}^{N} n b_{n,k}$ is the selected \ac{ru} index at time slot $k$ and $\mathbf{p}_{n_k}$ denotes the coordinate of the selected \ac{ru}.
To maximize the sum \ac{se} for $K$ users, the optimization problem can be formulated as follows:
\begin{problem}\label{pb:ss_multi_user}
  \begin{alignat}{2}
        \underset{\mathbf{\mathcal{P},\mathcal{B}}}{\rm{max}}&\quad \frac{1}{K} \sum\nolimits_{k=1}^K \log_2\left(1+\gamma_{k}^{(\mathrm{MS})}(n_k)\right)\label{pb:obj_ss_multi_user}
        \\ s.t. &\quad \frac{1}{K} \sum\nolimits_{k=1}^K P_k\le P \quad P_k\ge0 \quad \forall k\in\mathcal{K} \label{pb:cons_ss_multi_user_power} \\
        &\quad \sum\nolimits_{n=1}^Nb_{n,k}=1 \quad \forall k \in \mathcal{K} \label{pb:cons_ss_multi_user_activation_1} \\
        &\quad b_{n,k}\in\{0,1\} \quad \forall n \in \mathcal{N}\quad  k \in \mathcal{K}. \label{pb:cons_ss_multi_user_activation_2}
  \end{alignat}
\end{problem}
where $\mathcal P\triangleq\{P_1,\ldots,P_K\}$ and $\mathcal B\triangleq \{\mathbf b_1,\ldots,\mathbf b_K\}$ collect the transmit powers and \ac{ru}-selection vectors across the entire \ac{tdma} frame, respectively.
Here, $\mathbf{b}_k\triangleq [b_{1,k},\ldots,b_{N,k}]^{\mathsf{T}}$ represents the \ac{ru}-selection vector for the \ac{pmf} at time slot $k$.
Moreover, since an optimal \ac{ru} can be selected in each slot independently of the power allocated to that slot, we employ a two-stage algorithm to optimally solve problem \eqref{pb:ss_multi_user}, which is detailed as follows:
\begin{itemize}
    \item \textbf{Step I, Optimal \ac{ru} Selection}: In this step, the \ac{ru} selection is determined individually for each time slot.
    For fixed transmit powers $\mathcal{P}$, the optimal solution to \ac{ru} selection can be obtained using the methods developed in Section~\ref{sect:single_user_ss_case}, and is denoted by $\mathcal B^\star\triangleq \{\mathbf b_1^\star,\ldots,\mathbf b_K^\star\}$.
    In particular, for an arbitrary time slot $k$, $\mathbf b_k^\star$ is constructed by setting its $n_k^\star$-th entry to one and the remaining entries to zero.
    This construction also satisfies constraints \eqref{pb:cons_ss_multi_user_activation_1} and \eqref{pb:cons_ss_multi_user_activation_2}.

    \item \textbf{Step II, Optimal Power Allocation:} After substituting $\mathcal{B}^\star$, the remaining problem is related to $\mathcal{P}$, which can be solved optimally using water-filling. 
    For the $k$-th time slot, the optimal transmit power is derived as $P_{k}^{\star}=\max \left\{ 0,\vartheta -\frac{\psi _{n_{k}^{\star}}^{2}+\frac{\sigma _{\mathrm{u}}^{2}}{\eta}\left\| \mathbf{p}_{n_{k}^{\star}}-\mathbf{r}_k \right\| ^2}{|A_{n_{k}^{\star}}|^2} \right\}$, where the water level $\vartheta$ is solved via bisection search over $\sum\nolimits_{k=1}^K{P_{k}^{\star}}=KP$.
\end{itemize}
Based on the above, the sum-\ac{se} maximization problem in the multi-user single-\ac{pmf} case is solved optimally with a computational complexity of $\mathcal{O}(K\log(1/\epsilon))$ with $\epsilon$ being the resolution of the bisection search.

\section{Using Multiple PMFs}\label{sect:multiple}
\begin{figure}
    \centering
    \includegraphics[width=0.8\linewidth]{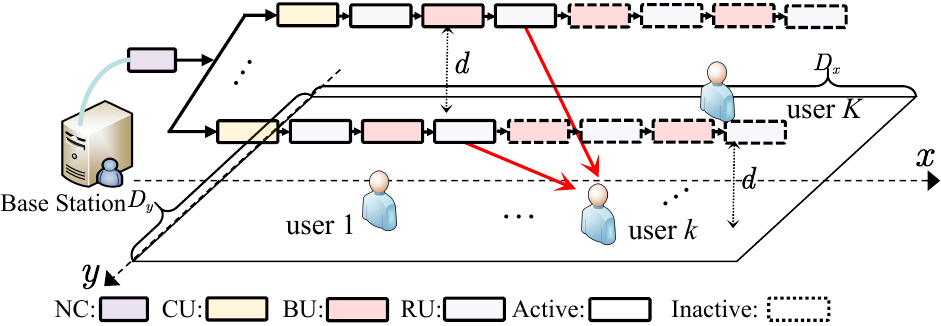}
    \caption{Illustration of the multiple-PMF scenario.}
    \label{fig:multi_pmf}
\end{figure}
In this section, we consider the multiple-\ac{pmf} scenario, where $M$ \acp{pmf} are deployed and controlled by their respective \acp{cu}, which are connected to a common \ac{nu}.
The system model is illustrated in Fig.~\ref{fig:multi_pmf}.
In particular, the \acp{pmf} are placed parallel to the $x$-axis and parallel to the $XOY$ plane at a height of $d$, so that $z_{m,n}=d$, $\forall m,n$.
For a service area $D_x \times D_y$, the \acp{pmf} are separated with a uniform interval $\Delta_{\rm{pmf}} \triangleq D_y/M$.
Letting the $y$-coordinate of the first \ac{pmf} be $y_1=D_y/(2M)$, we have $y_{m,n}=y_1+(m-1)\Delta_{\rm{pmf}}$, $\forall n$.
Unlike the single-\ac{pmf} case, baseband beamforming can be realized as each \ac{pmf} is fed by its own \ac{rf} chain.
In what follows, we first consider the single-user case to gain insights into this system.
Then, we extend our analysis to the multi-user case, where \ac{sdma} is used via baseband beamforming.

\subsection{Single-User Multiple-PMF (SM) Case} \label{sect:single_user_multiple_pmf}
As $K=1$, we drop the user index for brevity.
Define the baseband beamforming vector as $\mathbf{w} \in \mathbb{C}^{M \times 1}$, which satisfies $\|\mathbf{w}\|^2 \le 1$.
The input signal to the \ac{pa} of the $m$-th \ac{cu} is given by $x_m[t]=w_mx[t]$, with $\mathbb{E}[|x[t]|^2]=P$, so that the total average input signal power satisfies $\sum\nolimits_{m=1}^{M}\mathbb{E}[|x_m[t]|^2]=P\|\mathbf{w}\|^2\le P$.
In this case, the received signal can be expressed as follows:
\begin{align}
    y\left[ t \right]
    &=\sum\nolimits_{m=1}^M{ w_m \sum\nolimits_{n=1}^N{b_{m,n} h_{m,n}A_{m,n}x\left[ t \right]}}\notag\\
    &\quad+\sum\nolimits_{m=1}^M{\sum\nolimits_{n=1}^N{b_{m,n}h_{m,n}z_{m,n}\left[ t \right]}}+u\left[ t \right], \label{eq:signal_sm} 
\end{align}
where $w_m \triangleq [\mathbf{w}]_m$ is the $m$-th beamforming coefficient.
We note that the \ac{pa} noise is introduced after baseband beamforming and is therefore not multiplied by $w_m$.
Assuming independent \ac{pa} noises across different \acp{pmf}, the corresponding \ac{snr} can be expressed as follows:
\begin{align}
    \gamma ^{\left( \mathrm{SM} \right)}(\mathbf{w}, \mathbf{B})&=\frac{P\left|\sum\nolimits_{m=1}^M{w_m\sum\nolimits_{n=1}^N{b_{m,n}h_{m,n}A_{m,n}}}\right|^2}{\sigma_{\mathrm{u}}^2+\sum\nolimits_{m=1}^M{\sum\nolimits_{n=1}^N{b_{m,n}|h_{m,n}|^2\psi_{n}^2}}}, \label{eq:snr_sm}
\end{align}
which is determined by the \ac{ru}-selection matrix defined as $\mathbf{B}=[\mathbf{b}_{1}, \ldots, \mathbf{b}_{M}]^{\mathsf{T}} \in \mathbb{R}^{M \times N}$ and the baseband beamforming vector $\mathbf{w}$.
In order to maximize \ac{se}, the optimization problem can be formulated as follows:
\begin{problem}\label{pb:sm_single_user_power}
    \begin{alignat}{2}
        \underset{\mathbf{w},\mathbf{B}}{\rm{max}}&\quad \log_2\left(1+\gamma^{(\mathrm{SM})}(\mathbf{w},\mathbf{B})\right)\label{pb:obj_sm_single_user_power} \\
        s.t. &\quad \|\mathbf{w}\|^2 \le 1 \label{pb:cons_sm_single_user_power}\\
        &\quad \sum\nolimits_{n=1}^N{[\mathbf{B}]_{m,n}}=1 ~~\forall m \in \mathcal{M} \label{pb:cons_sm_single_user_activation_1}\\
        &\quad [\mathbf{B}]_{m,n}\in\{0,1\}~~\forall n \in \mathcal{N}\quad  m\in\mathcal{M}.
        \label{pb:cons_sm_single_user_activation_2}
    \end{alignat}
\end{problem}
Noticing that maximizing \eqref{pb:obj_sm_single_user_power} is equivalent to maximizing \eqref{eq:snr_sm} and the optimal beamforming vector $\mathbf{w}^\star$ must satisfy $\|\mathbf{w}^\star\|=1$, we present the optimal solution to problem \eqref{pb:sm_single_user_power}.
Since the beamforming coefficients appear only in the numerator of \eqref{eq:snr_sm}, we can rewrite this term as $P|\sum\nolimits_{m=1}^M{\sum\nolimits_{n=1}^N{b_{m,n}w_mh_{m,n}A_{m,n}}}|^2=P|\tilde{\mathbf{h}}^{\mathsf{T}}(\mathbf{B})\mathbf{w}|^{2}$, where $\tilde{\mathbf{h}}(\mathbf{B})\triangleq [\sum\nolimits_{n=1}^N{b_{1,n}h_{1,n}A_{1,n}}, \ldots ,\sum\nolimits_{n=1}^N{b_{M,n}h_{M,n}A_{M,n}}]^{\mathsf T}\in\mathbb C^{M\times1}$.
For fixed $\mathbf{B}$, the Cauchy--Schwarz inequality yields an optimal beamforming vector in the \ac{mrt} direction, given by
\begin{align}
    \mathbf{w}^{\star}=\tilde{\mathbf{h}}^*(\mathbf{B})/\|\tilde{\mathbf h}(\mathbf{B})\|. \label{eq:mrt_sm} 
\end{align}
Substituting $\mathbf{w}^{\star}$ into \eqref{eq:snr_sm} yields
\begin{align}
    \gamma^{(\mathrm{SM})}(\mathbf{w}^{\star},\mathbf{B}) &\overset{(a)}{=}\frac{P\sum\nolimits_{m=1}^M{\left|\sum\nolimits_{n=1}^N{b_{m,n}h_{m,n}A_{m,n}}\right|^2}}{\sigma_{\mathrm{u}}^2+\sum\nolimits_{m=1}^M{\sum\nolimits_{n=1}^N{b_{m,n}|h_{m,n}|^2\psi_{n}^2}}} \notag \\
    &\overset{(b)}{=}\frac{P\sum\nolimits_{m=1}^M{\sum\nolimits_{n=1}^N{b_{m,n}|h_{m,n}|^2|A_{m, n}|^2}}}{\sigma_{\mathrm{u}}^2+\sum\nolimits_{m=1}^M{\sum\nolimits_{n=1}^N{b_{m,n}|h_{m,n}|^2\psi_{n}^2}}}\notag\\
    &\overset{(c)}{=}
    \frac{P\sum\nolimits_{m=1}^M{S_{m,n_m}}}{\sigma_{\mathrm{u}}^2+\sum\nolimits_{m=1}^M{D_{m,n_m}}}, \label{eq:snr_sm_mrt} 
\end{align}
where step $(a)$ follows from $|\tilde{\mathbf h}^{\mathsf T}(\mathbf B)\mathbf w^\star|^2 =\|\tilde{\mathbf h}(\mathbf B)\|^2$; step $(b)$ follows from constraints \eqref{pb:cons_sm_single_user_activation_1} and \eqref{pb:cons_sm_single_user_activation_2}; and step $(c)$ is achieved by defining the following quantities:
\begin{align}
    S_{m,n_m} &\triangleq \sum\nolimits_{n=1}^N{b_{m,n}|h_{m,n}|^2 |A_{m,n}|^2} =|h_{m,n_m}|^2|A_{m,n_m}|^2,\notag\\
    D_{m,n_m} &\triangleq \sum\nolimits_{n=1}^N{ b_{m,n}|h_{m,n}|^2\psi_{n}^2}=|h_{m,n_m}|^2\psi_{n_m}^2, \notag
\end{align}
where $n_m$ denotes the selected \ac{ru}'s index of the $m$-th \ac{pmf}, i.e., the position of the nonzero entry in $\mathbf{b}_m$.
Here, $S_{m,n_m}$ and $D_{m,n_m}$ denote the effective channel power gain and the received \ac{pa}-noise power, respectively.

To obtain the optimal solution $\mathbf{B}^\star$ to the remaining sub-problem \ac{wrt} \ac{ru} selection, we adopt Dinkelbach's approach, which is often used to address the fractional form in the \ac{snr} expression \cite{dinkelbach1967nonlinear,shen2018fractional,schaible1976fractional}.
First, we introduce an auxiliary variable $\beta$ and denote the optimal \ac{snr} by
\begin{align}
    \beta^{\star}=\max_{\mathbf{n}}\frac{P\sum\nolimits_{m=1}^M{S_{m,n_m}}}{\sigma_{\mathrm{u}}^2+\sum\nolimits_{m=1}^M{D_{m,n_m}}}, \label{eq:sm_dinkelbach_optimal_value}
\end{align}
where $\mathbf{n} \triangleq[n_1,n_2,\ldots,n_M]^{\mathsf{T}} \in\mathcal{N}^{M}$ collects the selected \ac{ru} indices from all $M$ \acp{pmf}, and is equivalent to $\mathbf{B}$.
Then, we construct the optimal-value function of the parametric subproblem as follows:
\begin{align}
    g(\beta)&=\max_{\mathbf{n}}\left(P\sum\nolimits_{m=1}^M{S_{m,n_m}}\right.\notag\\
    &\qquad\left.-\beta\left(\sigma_{\mathrm{u}}^2+\sum\nolimits_{m=1}^M{D_{m,n_m}}\right)\right)\notag\\
    &=\max_{\mathbf n}\left(\sum\nolimits_{m=1}^M{\left(P S_{m,n_m}-\beta D_{m,n_m}\right)}-\beta\sigma_{\mathrm{u}}^2\right)
    \notag\\
    &= \sum\nolimits_{m=1}^M\max_{n_m\in\mathcal N}\left(P S_{m,n_m}-\beta D_{m,n_m}\right)-\beta\sigma_{\mathrm{u}}^2.\label{eq:sm_dinkelbach_value_function} 
\end{align}
By introducing $\beta$ and defining $g(\beta)$, the optimization over the \ac{snr} expression can be solved iteratively.
Specifically, define an iteration as completing one $\mathbf{n}$ update and one $\beta$ update, and index iterations using $l\in\mathcal{L}\triangleq\{1,\ldots,L\}$ with $L$ being the maximal allowed number of iterations.
For iteration $l$, the steps are summarized as follows:
\begin{itemize}
    \item \textbf{Step 1, Update \ac{ru} Selection:}
    For $\beta^{(l-1)}$, we have
    \begin{align*}
        &g(\beta^{(l-1)})= \notag \\
        &\sum\nolimits_{m=1}^M\max_{n_m\in\mathcal N}\left(P S_{m,n_m}-\beta^{(l-1)}D_{m,n_m}\right)-\beta^{(l-1)}\sigma_{\mathrm{u}}^2.
    \end{align*}
    Since $\beta^{(l-1)}\sigma_{\mathrm{u}}^2$ is a constant, this expression can be divided into $M$ independent subproblems, each defined as follows:
    \begin{align}
        n_m^\star \in \arg\max\nolimits_{n_m\in\mathcal N}
        \left(PS_{m,n_m}-\beta^{(l-1)}D_{m,n_m}\right).
        \label{eq:sm_dinkelbach_ru_update} 
    \end{align}
    Since $\mathcal{N}$ is a finite discrete set, $n_m^\star$ can be obtained via one-dimensional search.
    By applying one-dimensional search over all $M$ subproblems,
    $\mathbf{n}_\star^{(l)}\triangleq[n_1^\star,\ldots,n_M^\star]^{\mathsf{T}}$ is constructed.

    \item \textbf{Step 2, Update Auxiliary Variable:} 
    Using $\mathbf{n}_\star^{(l)}$, the auxiliary variable can be updated by
    \begin{align}
        \beta^{(l)}=\frac{P\sum\nolimits_{m=1}^M{S_{m,n_m^\star}}}{\sigma_{\mathrm{u}}^{2}+\sum\nolimits_{m=1}^M{D_{m,n_m^\star}}}. \label{eq:sm_dinkelbach_beta_update} 
    \end{align}
\end{itemize}
By repeating the above procedures until $g(\beta^{(l-1)})=0$, the optimal solution for $\mathbf{B}$ can be obtained.
The detailed algorithm is summarized in Algorithm~\ref{alg:socp_sca}, and the corresponding computational complexity is $\mathcal{O}(LMN)$.
\begin{algorithm}[t!]
    \caption{Dinkelbach-Based RU Selection and Beamforming}
    \label{alg:socp_sca}
     \small 
    \begin{algorithmic}[1]
        \STATE{Initialize $l=0$, a feasible
        $\mathbf{n}_{\star}^{(0)}$, $L\ge1$, and $\epsilon>0$\;}
        \STATE{Compute $\beta^{(0)}$ using \eqref{eq:sm_dinkelbach_beta_update} for $\mathbf{n}_{\star}^{(0)}$\;}
        \REPEAT
            \STATE{Set $l\leftarrow l+1$\;}
            \FOR{$m=1,\ldots,M$}
                \STATE{Obtain $n_m^\star$ by solving \eqref{eq:sm_dinkelbach_ru_update} via one-dimensional search\;}
            \ENDFOR
            \STATE{Construct
            $\mathbf{n}_{\star}^{(l)}=[n_1^\star,\ldots,n_M^\star]^{\mathsf T}$\;}
            \STATE{Update $\beta^{(l)}$ using \eqref{eq:sm_dinkelbach_beta_update}\;}
            \STATE{Evaluate $g(\beta^{(l-1)})$ using \eqref{eq:sm_dinkelbach_value_function}\;}
        \UNTIL{$g(\beta^{(l-1)})\le\epsilon\sigma_{\mathrm{u}}^{2}\beta^{(l)}$ or $l=L$}
        \STATE{Recover the selection matrix $\mathbf{B}$ from $\mathbf{n}_{\star}^{(l)}$\;}
        \STATE{Compute $\mathbf w$ using \eqref{eq:mrt_sm} for the recovered $\mathbf B$\;}
        \RETURN{$\mathbf B$ and $\mathbf w$}
    \end{algorithmic}
\end{algorithm}
The convergence and global optimality are guaranteed by the following proposition:
\begin{proposition}(Convergence and Global Optimality)
\label{prop:sm_dinkelbach}
From any feasible initial \ac{ru} selection, Algorithm~\ref{alg:socp_sca} generates a non-decreasing sequence $\{\beta^{(l)}\}_{l=1}^L$.
With no iteration limit and the exact stopping condition $g(\beta^{(l-1)})=0$, the algorithm terminates after finitely many iterations and attains a globally optimal solution to problem~\eqref{pb:sm_single_user_power}.
Moreover, if the tolerance condition $g(\beta^{(l-1)})\le \epsilon\sigma_{\mathrm{u}}^{2}\beta^{(l)}$ is satisfied, the gap to the globally optimal \ac{snr} is bounded as follows:
\begin{align}
    0\le\beta^\star-\beta^{(l)}\le\epsilon\beta^{(l)},\label{eq:sm_dinkelbach_guarantee}
\end{align}
where $\epsilon>0$ is a prescribed tolerance.
\end{proposition}
\begin{proof}
    See Appendix \ref{appendix:prop}.
\end{proof}

\subsection{Multiple-User Multiple-PMF (MM) Case}
In this subsection, we consider the multiple-user multiple-\ac{pmf} case, where $K$ users are served via \ac{sdma}.
Define the baseband beamforming matrix as $\mathbf{W}\triangleq [\mathbf{w}_1, \ldots, \mathbf{w}_K] \in \mathbb{C}^{M \times K}$, where $\mathbf{w}_k$ denotes the beamforming vector for the $k$-th user.
Letting $s_k[t]$ be the intended signal for the $k$-th user, we assume that the signals for different users are mutually independent and zero-mean with $\mathbb{E}[|s_k[t]|^2]=P$.
Hence, the received signal at the $k$-th user can be expressed as follows:
\begin{align}
    y_k[t]&=\sum\nolimits_{m=1}^M{\sum\nolimits_{n=1}^N{b_{m,n}h_{m,n,k}A_{m,n}w_{m,k}s_k[t]}} \notag \\
	&+\sum\nolimits_{j=1,j\ne k}^K{\sum\nolimits_{m=1}^M{\sum\nolimits_{n=1}^N{b_{m,n}h_{m,n,k}A_{m,n}w_{m,j}s_j[t]}}} \notag \\
    &+\sum\nolimits_{m=1}^M{\sum\nolimits_{n=1}^N{b_{m,n}h_{m,n,k}z_{m,n}[t]+u_k[t]}}.
\end{align}
For notational compactness, we define the effective channel vector $\tilde{\mathbf h}_k(\mathbf{B})\in\mathbb{C}^{M\times1}$, in which $[\tilde{\mathbf{h}}_k(\mathbf B)]_m=\sum_{n=1}^{N}b_{m,n}h_{m,n,k}A_{m,n}$.
Thus, the received signal can be rewritten as follows:
\begin{align}
    y_k[t]&=\tilde{\mathbf{h}}_{k}^{\mathsf{T}}\left( \mathbf{B} \right) \mathbf{w}_ks_k\left[ t \right] +\sum\nolimits_{j=1,j\ne k}^K{\tilde{\mathbf{h}}_{k}^{\mathsf{T}}\left( \mathbf{B} \right) \mathbf{w}_js_j\left[ t \right]}+\tilde{z}_k[t], \notag
\end{align}
where $\tilde{z}_k[t]\triangleq \sum\nolimits_{m=1}^M{\sum\nolimits_{n=1}^N{b_{m,n}h_{m,n,k}z_{m,n}[t]+u_k[t]}}$ represents the effective noise.
Accordingly, the \ac{sinr} for the $k$-th user can be expressed as follows:
\begin{align}
    \gamma_k ^{(\mathrm{MM)}}(\mathbf{W},\mathbf{B})=\frac{P\left| \tilde{\mathbf{h}}_{k}^{\mathsf{T}}\left( \mathbf{B} \right) \mathbf{w}_k \right|^2}{P\sum\nolimits_{j=1,j\ne k}^K{\left| \tilde{\mathbf{h}}_{k}^{\mathsf{T}}\left( \mathbf{B} \right) \mathbf{w}_j \right|^2+\nu_k\left( \mathbf{B} \right)}},
\end{align}
where the variance of the effective noise is given by 
$\nu_k\left( \mathbf{B} \right) \triangleq \mathbb{E} [ \left| \tilde{z}_k[t] \right|^2 ] =\sigma _{\mathrm{u}}^{2}+\sum\nolimits_{m=1}^M{\sum\nolimits_{n=1}^N{b_{m,n}\left| h_{m,n,k} \right|^2\psi _{n}^{2}}}$.
To maximize the sum \ac{se}, the optimization problem can be formulated as follows:
\begin{problem}\label{pb:mm_multi_user_power}
    \begin{alignat}{2}
        \underset{\mathbf{W},\mathbf{B}}{\mathrm{max}}&\quad \sum\nolimits_{k=1}^{K}\log_2\left(1+\gamma_k^{(\mathrm{MM})}(\mathbf{W},\mathbf{B})\right) \label{pb:obj_mm_multi_user_power}\\
        \mathrm{s.t.} &\quad \|\mathbf{W}\|_{\mathrm{F}}^2\le 1 \label{pb:cons_mm_multi_user_power}\\
        &\quad \sum\nolimits_{n=1}^{N}[\mathbf{B}]_{m,n}=1 ~~\forall m\in\mathcal{M} \label{pb:cons_mm_multi_user_activation_1}\\
        &\quad [\mathbf{B}]_{m,n}\in\{0,1\} ~~\forall m\in\mathcal{M}\quad n\in\mathcal{N}.
        \label{pb:cons_mm_multi_user_activation_2}
    \end{alignat}
\end{problem}
Constraint \eqref{pb:cons_mm_multi_user_power} ensures that the total average input signal power satisfies $\sum\nolimits_{m=1}^{M}\mathbb{E}[|x_m[t]|^2]=P\|\mathbf{W}\|_{\mathrm F}^2\le P$, since the signal at the \ac{pa} input of the $m$-th \ac{cu} is given by $x_m[t]=\sum\nolimits_{k=1}^{K}w_{m,k}s_k[t]$; and constraints \eqref{pb:cons_mm_multi_user_activation_1} and \eqref{pb:cons_mm_multi_user_activation_2} ensure that exactly one \ac{ru} is selected for signal radiation on each \ac{pmf}.
Problem \eqref{pb:mm_multi_user_power} is nonconvex due to: i)~Inter-user interference, ii)~the coupling between $\mathbf{W}$ and $\mathbf{B}$, and iii)~the binary selection constraints.
To address this problem, we first develop a \ac{wmmse}-based algorithm to maximize the sum \ac{se} by alternating between baseband beamforming and \ac{ru} selection.
As a lower-complexity alternative, we use \ac{zf} to determine the beamforming directions and water-filling to allocate power for each candidate \ac{ru} selection.
\subsubsection{WMMSE-based Method} 
To solve problem \eqref{pb:mm_multi_user_power}, a \ac{wmmse}-based \ac{ao} is leveraged, which updates the beamforming matrix $\mathbf{W}$ and the selection matrix $\mathbf{B}$ sequentially.
We define $R_k(\mathbf{W},\mathbf{B}) \triangleq \log _2( 1+\gamma _{k}^{\left( \mathrm{MM} \right)}(\mathbf{W},\mathbf{B}) )$ and the sum \ac{se} as $R(\mathbf W,\mathbf B)\triangleq\sum\nolimits_{k=1}^K R_k(\mathbf{W},\mathbf{B})$.
The corresponding two steps are detailed as follows:
\begin{itemize}
    \item \textbf{Step 1, Update Beamforming Matrix for Fixed $\mathbf{B}$}:
    For fixed $\mathbf{B}$, we first address the fractional expression of the \ac{sinr}.
    Following \cite{shi2011an}, we use a scalar equalizer $c_k\in \mathbb{C}$ to construct the estimate $\hat{s}_k[t] = c_k^* y_k[t]$.
    Hence, the normalized \ac{mse} between the original signal $s_k[t]$ and the estimated signal $\hat{s}_k[t]$ is defined as follows:
    \begin{align}
    e_k &\triangleq\frac{1}{P}\mathbb E\left[ |\hat{s}_k[t]-s_k[t]|^2 \right] \notag\\
    &=|c_k|^2 \left(\sum\nolimits_{j=1}^K \left|\tilde{\mathbf h}_k^{\mathsf{T}}(\mathbf{B})\mathbf{w}_j\right|^2 +\frac{1}{P}\nu_k(\mathbf{B})\right)\notag\\
    &\quad-2\Re\left\{c_k^*\tilde{\mathbf{h}}_k^{\mathsf{T}}(\mathbf{B})\mathbf{w}_k\right\}+1.\label{eq:mse_k}
    \end{align}
    Introducing an auxiliary \ac{mse} weight $\omega_k>0$ yields:
    \begin{align}
         R_k(\mathbf{W},\mathbf{B})=\max _{c_k\in \mathbb{C} ,\omega _k>0}\frac{\ln \omega _k-\omega _ke_k+1}{\ln 2}. \notag
    \end{align}
    Accordingly, for fixed $\mathbf{B}$, maximizing the sum \ac{se} is equivalent to minimizing the \ac{wmmse} objective, i.e., $\sum\nolimits_{k=1}^K (\omega_k e_k-\ln\omega_k)$, under the constraints $\|\mathbf W\|_{\mathrm F}^2{\le 1}$ and $\omega_k>0$, $\forall k$.
    The following steps are used to update $c_k$, $\omega_k$, and $\mathbf{w}_k$ successively.
   In particular, the \ac{mmse} receiver is
   \begin{align}
        c_k\triangleq \frac{\tilde{\mathbf{h}}_{k}^{\mathsf{T}}(\mathbf{B})\mathbf{w}_k}{\sum\nolimits_{j=1}^K{\left| \tilde{\mathbf{h}}_{k}^{\mathsf{T}}(\mathbf{B})\mathbf{w}_j \right|^2}+\frac{1}{P}\nu _k(\mathbf{B})}. \label{eq:c_k}
    \end{align}
   By plugging $c_k$ into \eqref{eq:mse_k}, the resulting minimum value of $e_k$ is given by $e_{k,\mathrm{MMSE}} =1/(1+\gamma_k^{(\mathrm{MM})}(\mathbf{W},\mathbf{B}))$.
    Hence, the auxiliary \ac{mse} weight is updated by 
    \begin{align} 
        \omega_k = e_{k, \mathrm{MMSE}}^{-1}. \label{eq:omega_update}
    \end{align}
    For fixed $\mathbf{B}$ and $\{c_k,\omega_k\}_{k=1}^K$, the resulting problem is convex \ac{wrt} $\mathbf{W}$.
    Therefore, the optimal beamforming matrix can be derived as follows:
    \begin{align}
        \mathbf{w}_k=\left(\mathbf{Q}  +\lambda \mathbf{I}_M \right) ^{\dagger}\omega _kc_k\tilde{\mathbf{h}}_{k}^{*}\left( \mathbf{B} \right), \label{eq:mm_wmmse_beamforming_update}
    \end{align}
    where $\mathbf{Q}\triangleq\sum\nolimits_{k=1}^K{\omega _k\left| c_k \right|^2\tilde{\mathbf{h}}_{k}^{*}\left( \mathbf{B} \right) \tilde{\mathbf{h}}_{k}^{\mathsf{T}}\left( \mathbf{B} \right)}$, and $\lambda\ge 0$ is the Lagrange multiplier for constraint $\|\mathbf{W}\|_{\mathrm{F}}^2 \le 1$.
    If the update with $\lambda=0$ satisfies $\|\mathbf{W}\|_{\mathrm{F}}^2\le1$, $\lambda=0$ is chosen; otherwise, a bisection search method is invoked to obtain a positive $\lambda$ satisfying $\|\mathbf{W}\|_{\mathrm{F}}^2=1$.
    The above updates are repeated until the objective converges.

    \item \textbf{Step 2, Update RU Selection for Fixed $\mathbf{W}$}:
    For fixed $\mathbf{W}$, the selection matrix is updated by sequentially optimizing the selected \ac{ru} on each \ac{pmf}.
    Let $\mathbf{B}_m(n)$ denote the selection matrix obtained by selecting the $n$-th \ac{ru} on the $m$-th \ac{pmf}, while keeping the selections on all other \acp{pmf} unchanged.
    The selected \ac{ru} index is
    \begin{align}
        n_m^{+} = \arg \max\nolimits_{n\in \mathcal{N}}  \sum\nolimits_{k=1}^K{R_k(\mathbf{W}, \mathbf{B}_m(n))}. \label{eq:wmmse_n_m_search}
    \end{align}
    We note that for each candidate, both the effective channels and noise powers are recomputed.
   As the search set $\mathcal{N}$ is finite, each \ac{pmf} update can be obtained by one-dimensional search, and the \acp{pmf} are updated sequentially in a Gauss--Seidel manner.
    In particular, for each \ac{pmf}, we compare all candidate \acp{ru} while keeping the selections on the other \acp{pmf} fixed, and choose the best candidate only if it strictly increases the sum \ac{se}.
    After traversing all candidates for one \ac{pmf}, we proceed to the next \ac{pmf} using the updated selections.
\end{itemize}
The above two steps are used in an alternating manner until the sum \ac{se} converges.
\begin{algorithm}[t!]
    \caption{WMMSE-Based Beamforming and RU Selection}
    \label{alg:wmmse}
    \small 
    \begin{algorithmic}[1]
        \STATE{Initialize a feasible $\mathbf{B}$, a nonzero feasible $\mathbf{W}$, $\epsilon_{\mathrm{in}}>0$, and $\epsilon_{\mathrm{out}}>0$\;}
        \REPEAT
            \STATE{Set $R_{\mathrm{out}} \triangleq R(\mathbf{W},\mathbf{B})$\;}
            \REPEAT
                \STATE{Set $R_{\mathrm{in}}=R(\mathbf{W},\mathbf{B})$\;}
                \STATE{Update $c_k$, $\forall k$, using \eqref{eq:c_k}\;}
                \STATE{Update $\omega_k$, $\forall k$, using \eqref{eq:omega_update}\;}
                \STATE{Update $\mathbf{W}$ using \eqref{eq:mm_wmmse_beamforming_update}\;}
            \UNTIL{$R(\mathbf{W},\mathbf{B})-R_{\mathrm{in}} \le\epsilon_{\mathrm{in}} \max\{1,R_{\mathrm{in}}\}$}
            \FOR{$m=1,\ldots,M$}
                \STATE{Obtain $n_m^{+}$ using
                \eqref{eq:wmmse_n_m_search} while keeping the selections on all other \acp{pmf} fixed\;}
                \STATE{Update $\mathbf B\leftarrow\mathbf B_m(n_m^+)$ only if it strictly increases the sum \ac{se} \;}
            \ENDFOR
        \UNTIL{$R(\mathbf{W},\mathbf{B})-R_{\mathrm{out}} \le\epsilon_{\mathrm{out}} \max\{1,R_{\mathrm{out}}\}$}
        \RETURN{$\mathbf{W}$ and $\mathbf{B}$}
    \end{algorithmic}
\end{algorithm}
The overall procedure is summarized in Algorithm~\ref{alg:wmmse}, where $\epsilon_{\mathrm{in}}>0$ and $\epsilon_{\mathrm{out}}>0$ are the stopping tolerances for the inner and outer iterations, respectively.
Since both steps produce a non-decreasing sum \ac{se}, which is upper-bounded under the transmit-power constraint and strictly positive receiver-noise variance, the objective values converge.
Let $L_{\mathrm{out}}$ and $L_{\mathrm{in}}$ be the number of outer iterations and the maximum number of inner iterations performed per outer iteration, respectively.
The overall computational complexity is $\mathcal{O}(L_{\mathrm{out}}(L_{\mathrm{in}}(M^3+M^2K+MK^2)+MNK^2))$.

\subsubsection{ZF-Based Method} 
To reduce the computational complexity, we further propose a \ac{zf}-based method.
The core idea is to use \ac{zf} to eliminate inter-user interference and simplify the beamforming design to power allocation.
For a fixed \ac{ru}-selection pattern $\mathbf{B}$, we define the effective channel matrix as $\tilde{\mathbf{H}}(\mathbf{B}) \triangleq [\tilde{\mathbf{h}}_1^{}(\mathbf{B}), \ldots \tilde{\mathbf{h}}_K^{}(\mathbf{B})]^{\mathsf{T}} \in \mathbb{C}^{K \times M}$.
For a valid \ac{zf}, we assume $M \ge K$ and restrict the \ac{ru} selection patterns such that the resulting effective channel matrices have full row rank.
Thus, applying \ac{zf} yields
\begin{align}
    \mathbf{V}(\mathbf{B})&\triangleq \tilde{\mathbf{H}}^{\mathsf{H}}\left( \mathbf{B} \right) \left( \tilde{\mathbf{H}}^{}\left( \mathbf{B} \right) \tilde{\mathbf{H}}^{\mathsf{H}}\left( \mathbf{B} \right) \right) ^{-1}\notag \\
    &=\left[ \mathbf{v}_1\left( \mathbf{B} \right) ,\ldots,\mathbf{v}_K\left( \mathbf{B} \right) \right]. \label{eq:mm_zf_precoder}
\end{align}
Defining $a_k(\mathbf{B})\triangleq\|\mathbf{v}_k(\mathbf{B})\|^2=[(\tilde{\mathbf H}(\mathbf B) \tilde{\mathbf{H}}^{\mathsf{H}}(\mathbf{B}))^{-1}]_{k,k}$ and denoting the input signal power allocated to the $k$-th user across all \acp{cu} by $P_k \ge 0$, the beamformer for the $k$-th user can be expressed as follows:
\begin{align}
    \mathbf{w}_k=\sqrt{\frac{P_k}{Pa_k\left( \mathbf{B} \right)}}\mathbf{v}_k\left( \mathbf{B} \right). \label{eq:mm_zf_beamforming}
\end{align}
This normalization gives $P\|\mathbf{w}_k\|^2=P_k$, so that $\|\mathbf {W}\|_{\mathrm F}^2\le1$ is equivalently converted to $\sum_{k=1}^K P_k\le P$.
Since inter-user interference is eliminated via \ac{zf}, the resulting \ac{snr} is given by $\gamma _{k}^{\left( \mathrm{MM},\mathrm{ZF} \right)}=\frac{P_k}{a_k\left( \mathbf{B} \right) \nu _k\left( \mathbf{B} \right)}$, which is solely determined by transmit power $P_k$ for fixed $\mathbf{B}$.
Accordingly, the resulting problem is converted to a power allocation problem over $\mathcal{P}\triangleq \{P_1, \ldots, P_K\}$ subject to $\sum\nolimits_{k=1}^K P_k \le P$.
Accordingly, we propose the following two-step procedure to solve the sum \ac{se} problem:
    \begin{itemize}
    \item \textbf{Step 1, Update Power Allocation for Fixed $\mathbf{B}$:}
    By using \ac{zf}, the resulting power-allocation problem is convex and can be solved by the water-filling method.
    In particular, the optimal power for the $k$-th user can be expressed as follows:
    \begin{align}
        P^\star_k(\mathbf{B}) = \max\{0, \vartheta - a_k(\mathbf{B})\nu _k\left( \mathbf{B} \right)\}, \label{eq:mm_zf_power_update}
    \end{align}
    where the water-level $\vartheta$ is obtained by bisection search over the following condition: 
    \begin{align}
        \sum\nolimits_{k=1}^K \max \{0, \vartheta - a_k(\mathbf{B})\nu _k\left( \mathbf{B} \right)\} = P. \label{eq:mm_zf_water_level}
    \end{align}

    \item \textbf{Step 2, Update RU Selection:} With optimal power allocation recomputed for each candidate, the \ac{ru} selection policy can be obtained by the same Gauss--Seidel method used in the \ac{wmmse}-based method.
    Define $R_{\mathrm{ZF}}(\mathbf{B}) \triangleq \sum\nolimits_{k=1}^K \log_2(1+ P_k^\star(\mathbf{B})/(a_k(\mathbf{B})\nu _k\left( \mathbf{B} \right)))$.
    The update rule is given by 
    \begin{align}
        n_m^+=\arg\max\nolimits_{n\in\mathcal N} R_{\mathrm{ZF}}(\mathbf B_m(n)), \label{eq:mm_zf_ru_update}
    \end{align}
    where $\mathbf{B}_m(n)$ is defined in the same way as that in the \ac{wmmse}-based approach, i.e., the selection matrix obtained by selecting the $n$-th \ac{ru} on the $m$-th \ac{pmf}, while retaining the current selections on all other \acp{pmf}.
    Nevertheless, during this Gauss-Seidel process, matrix inversion is repeatedly computed, thereby causing computational burdens.
    To this end, we present the following matrix-inversion rule to avoid recomputing the contributions of the fixed \ac{ru} selections on the remaining \acp{pmf}.
    More specifically, define $\mathbf{C}\triangleq \tilde{\mathbf{H}}(\mathbf{B})\tilde{\mathbf{H}}^{\mathsf{H}}(\mathbf{B})$.
    Let $\mathbf{c}_{\mathrm{new}}$ and $\mathbf{c}_{\mathrm{old}}$ be the candidate and current $m$-th columns of the effective channel matrix, respectively.
    Since the \ac{ru} selections on the remaining \acp{pmf} are fixed, we have
    \begin{align}
        \mathbf{C}_m(n)&\triangleq \tilde{\mathbf{H}} (\mathbf{B}_m(n))\tilde{\mathbf{H}}^{\mathsf H}(\mathbf{B}_m(n))
        \notag\\
        &=\mathbf{C}-\mathbf{c}_{\mathrm{old}}^{}\mathbf{c}_{\mathrm{old}}^{\mathsf{H}}+\mathbf{c}_{\mathrm{new}}^{}\mathbf{c}_{\mathrm{new}}^{\mathsf H}.
        \label{eq:mm_zf_gram_update}
    \end{align}
    By defining $\mathbf{U}\triangleq [\mathbf{c}_{\mathrm{new}},\mathbf{c}_{\mathrm{old}}]$
    and $\mathbf{J}\triangleq[1,0 ; 0, -1]\in \mathbb{R}^{2 \times 2}$, $\mathbf{C}_m(n)$ can be rewritten as 
    $\mathbf{C}_m(n)=\mathbf{C} +\mathbf{U}\mathbf{J}\mathbf{U}^{\mathsf H}$.
    Applying the matrix inversion lemma gives
    \begin{align}
        \mathbf{C}_m^{-1}(n)&=\mathbf{C}^{-1}-\mathbf{C}^{-1}\mathbf{U}\left(\mathbf{J}+\mathbf{U}^{\mathsf{H}}\mathbf{C}^{-1}\mathbf{U}
        \right)^{-1}
        \mathbf{U}^{\mathsf{H}}\mathbf{C}^{-1}.
        \label{eq:mm_zf_inverse_update}
    \end{align}
    The update applies when $\mathbf{J}+\mathbf{U}^{\mathsf{H}}\mathbf {C}^{-1}\mathbf{U}$ is nonsingular, which is equivalent to the candidate effective channel matrix having full row rank.
    Thus, the current $\mathbf{C}^{-1}$ can be reused when evaluating all candidate \acp{ru} on the $m$-th \ac{pmf}, and each candidate only requires the inversion of a $2\times2$ matrix. 
    \end{itemize}
    Accordingly, the overall procedure is summarized in Algorithm~\ref{alg:mm_zf}.
    The corresponding computational complexity is given by $\mathcal{O}(MK^2+K^3+L_3MNK^2)$, where $L_3$ denotes the number of complete sweeps over all $M$ \acp{pmf}.
\begin{algorithm}[t!]
    \caption{ZF-Based Beamforming and RU Selection}
    \label{alg:mm_zf}
    \small 
    \begin{algorithmic}[1]
        \STATE{Precompute the effective channel and
        noise contribution of each candidate \ac{ru}\;}
        \STATE{Initialize a feasible $\mathbf{B}$\;}
        \STATE{Compute the current $\mathbf{C}^{-1}$ and noise powers $\{\nu_k(\mathbf{B})\}_{k=1}^{K}$\;}
        \REPEAT
            \STATE{Set $\mathbf{B}_{\mathrm{old}}=\mathbf{B}$\;}
            \FOR{$m=1,\ldots,M$}
                \FOR{$n\in\mathcal{N}$}
                    \STATE{Construct $\mathbf{U}$ for candidate $\mathbf{B}_m(n)$\;}
                    \IF{$\mathbf{J} +\mathbf{U}^{\mathsf{H}}\mathbf{C}^{-1} \mathbf{U}$ is nonsingular}
                        \STATE{Compute the candidate inverse via \eqref{eq:mm_zf_inverse_update}\;}
                        \STATE{Obtain $\{a_k\}_{k=1}^{K}$\;}
                        \STATE{Update the candidate noise powers from the current noise powers by replacing only the contribution of the $m$-th \ac{pmf}\;}
                        \STATE{Obtain $\{P_k^\star\}_{k=1}^{K}$ using \eqref{eq:mm_zf_power_update} and \eqref{eq:mm_zf_water_level}\;}
                        \STATE{Evaluate $R_{\mathrm{ZF}}(\mathbf{B}_m(n))$\;}
                    \ELSE
                        \STATE{Exclude this candidate\;}
                    \ENDIF
                \ENDFOR
                \STATE{Select the best feasible candidate using \eqref{eq:mm_zf_ru_update}\;}
                \IF{the best candidate strictly increases the sum \ac{se}}
                    \STATE{Update $\mathbf{B}$ and retain the corresponding $\mathbf{C}^{-1}$ and noise powers\;}
                \ENDIF
            \ENDFOR
        \UNTIL{$\mathbf{B}=\mathbf{B}_{\mathrm{old}}$}
        \STATE{Obtain $\{a_k\}_{k=1}^K$ from the diagonal of the final $\mathbf{C}^{-1}$\;}
        \STATE{Obtain the power allocation for the final $\mathbf{B}$ using \eqref{eq:mm_zf_power_update}
        and \eqref{eq:mm_zf_water_level}\;}
        \STATE{Construct $\mathbf{V}$ using \eqref{eq:mm_zf_precoder} and recover
        $\mathbf{W}$ using \eqref{eq:mm_zf_beamforming}\;}
        \RETURN{$\mathbf{W}$ and $\mathbf{B}$}
    \end{algorithmic}
\end{algorithm}

\section{Numerical Results} \label{sect:results}
In this section, simulation results will be used to evaluate the performance of the proposed resource allocation algorithms and analysis. 
Unless otherwise stated, the service area is $D_x \times D_y = 40~\mathrm{m} \times 12~\mathrm{m}$, and the \acp{pmf} are deployed at a height of $d=3~\mathrm{m}$.
Moreover, the number of \acp{ru} per \ac{pmf} is set as $N=13$, while the number of users is set as $K=4$.
Additionally, we use $M=6$ in the multiple-\ac{pmf} case.
For the Monte Carlo experiments, users are independently and uniformly distributed over the service area, and the results are averaged over $1000$ user deployments. 
According to \cite{kong2026radio}, we set $f_{\rm c}=140~\mathrm{GHz}$ and use $10^{-2.48/20}$ as the reference response magnitude for a $1$-m \ac{pmf} segment.
Assuming that the loss in dB scales linearly with segment length, we obtain $|H|\approx 10^{-4.1333/20}$ for the default segment length.
The power budget of the input signals is set as $P=0\,\mathrm{dBm}$.
The per-stage power gain is set as $|GH|^2 = 1.15$.
The receiver-noise variance is set as $\sigma_{\mathrm{u}}^2=2.007\times10^{-12}~\mathrm{W}$, and the noise variance introduced at each \ac{pa} output is set as $\sigma^2=1.606\times10^{-12}G^2~\mathrm{W}$.
For the proposed algorithms, we set the tolerance of Dinkelbach's method to $\epsilon=10^{-12}$, and set the convergence tolerances for both the inner and outer iterations of the \ac{wmmse}-based method to $10^{-5}$.
The following benchmarks are used in the simulations:
\begin{itemize}
    \item \textbf{Nearest \ac{ru} Selection (Nearest):}
    The nearest \ac{ru} on each \ac{pmf} is selected, while power allocation and beamforming follow the corresponding proposed methods.
    This benchmark illustrates the benefit of considering the cascaded feeding-path gain and accumulated \ac{pa} noise in \ac{ru} selection.

    \item \textbf{Centroid-based \ac{ru} Selection (Centroid):}
    Each \ac{pmf} selects the \ac{ru} closest to the geometric center of the users, based on which \ac{wmmse} and \ac{zf} beamforming are used.
    This benchmark demonstrates the benefit of jointly optimizing \ac{ru} selection and beamforming.

    \item \textbf{Conventional Antennas (Conve.):}
    A single antenna or an $M$-antenna array with half-wavelength spacing is deployed at height $d$ above the service-area center.
    The transmit power budget of this baseline is matched to the total signal power at the selected \ac{ru} outputs of the proposed scheme. 
    For \ac{tdma}, we match the frame-average power.
    Subsequently, the corresponding power allocation or beamforming method is applied under this budget.
    This benchmark illustrates the benefits of large-scale reconfigurability.

    \item \textbf{Exhaustive Search (Search):}
    All feasible \ac{ru} selections are enumerated, and the optimization for the remaining variables is the same as in this paper.
    This benchmark verifies the optimality of the solutions obtained from the closed-form rule and Dinkelbach's method.
\end{itemize}

\subsection{Using a Single PMF for Single- and Multi-User Cases}
\begin{figure}
    \centering
    \includegraphics[height=0.5\linewidth]{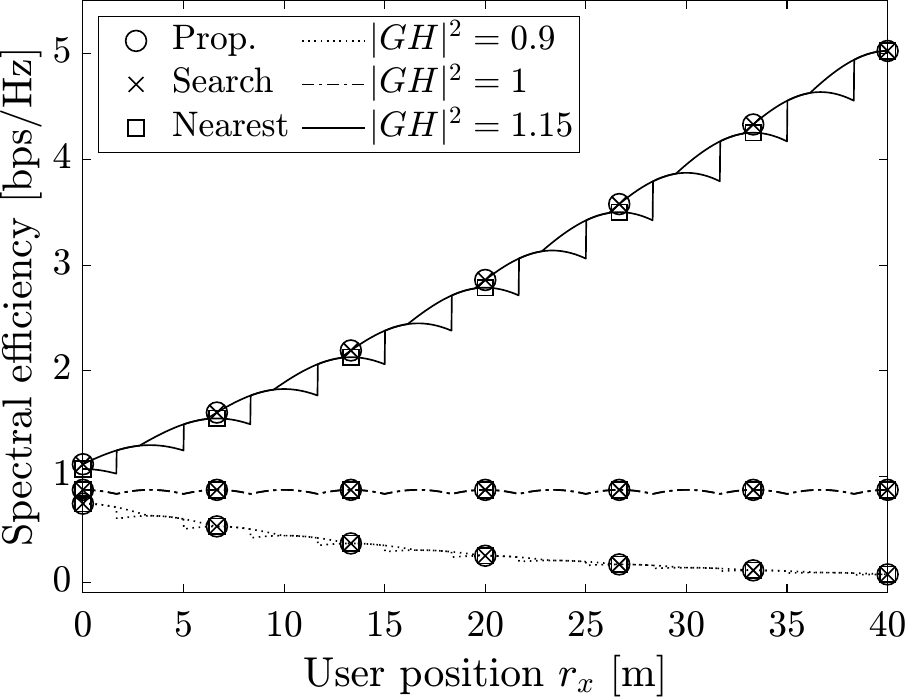}
    \caption{Illustration of \ac{se} versus the $x$-coordinate of the user for different per-stage power gains $|GH|^2=1.15, 1.00, 0.90$.}
    \label{fig:fig1_single_ru_seletion}
\end{figure}
Fig.~\ref{fig:fig1_single_ru_seletion} shows the achieved \ac{se} versus the $x$-coordinate of the user, i.e., $r_x$.
A single user with $r_y=6~\mathrm{m}$ is considered and the optimal \ac{ru} selection is obtained using the method in Section~\ref{sect:single_user_ss_case}.
As can be observed from this figure, the optimal \ac{ru} selection labeled as ``Prop.'' outperforms the heuristic nearest-\ac{ru} policy, i.e., ``Nearest''.
Moreover, the optimality of the proposed method is also validated by the exhaustive search labeled as ``Search''.
For different values of $|GH|^2$, the \ac{se} varies differently with $r_x$.
This is because $|GH|^2$ represents the combined effect of one \ac{pmf} segment and one \ac{pa} and determines how signal strength changes across the \ac{pmf}.
When $|GH|^2>1$, signals are amplified over stages.
Consequently, as $r_x$ increases, the user approaches \acp{ru} with larger cascaded feeding-path gains, leading to the observed increase in \ac{se}.
Conversely, when $|GH|^2<1$, the user is closer to the \acp{ru} with weaker feeding-path gains, causing the observed decrease in \ac{se}.
For $|GH|^2=1$, the cascaded feeding-path gain is independent of the selected \ac{ru}.
Thus, the resulting \ac{se} remains approximately constant.

\begin{figure}
    \centering
    \includegraphics[height=0.5\linewidth]{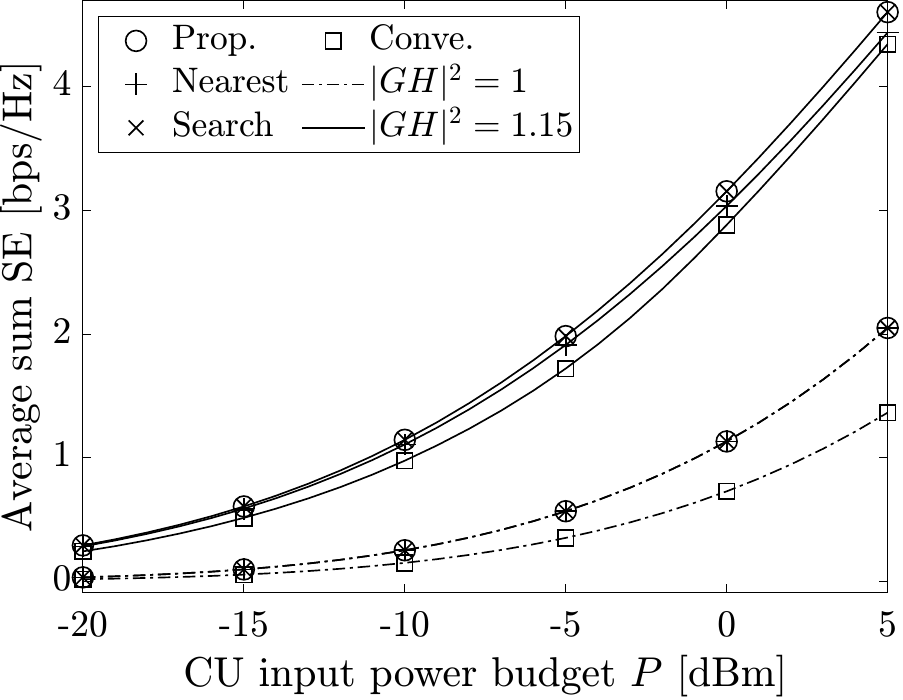}
    \caption{Illustration of average sum \ac{se} versus average \ac{cu} input signal power budget for $|GH|^2=1.00,1.15$.} 
    \label{fig:fig2_tdma_power_allocation}
\end{figure}
Fig.~\ref{fig:fig2_tdma_power_allocation} investigates the average sum \ac{se} of multiple users as a function of the average \ac{cu} input signal power budget.
Both quantities are averaged over the $K$ time slots in a \ac{tdma} frame.
Notably, we consider the case where the power gain per feeding stage is no less than unity, i.e., $|GH|^2=1.00, 1.15$, since $|GH|^2<1$ leads to cumulative signal attenuation along the feeding path.
We can see that the \ac{se} increases with an increasing average \ac{cu} input signal power budget.
For the same power, larger $|GH|^2$ enhances the \ac{se}, since the signal is amplified when propagating along a \ac{pmf}.
Moreover, the performance gap between the proposed method and the ``Nearest'' baseline widens with increasing $|GH|^2$, indicating that dedicated \ac{ru}-selection design is beneficial where $|GH|^2$ is large.
The optimality of the proposed algorithm is verified by the exhaustive search baseline, i.e., ``Search''.
Lastly, the \ac{rof-gpa} outperforms the ``Conve.'' baseline.

\subsection{Using Multiple PMFs for Single- and Multi-User Cases}
\begin{figure}[t]
    \centering
    \includegraphics[height=0.5\linewidth]{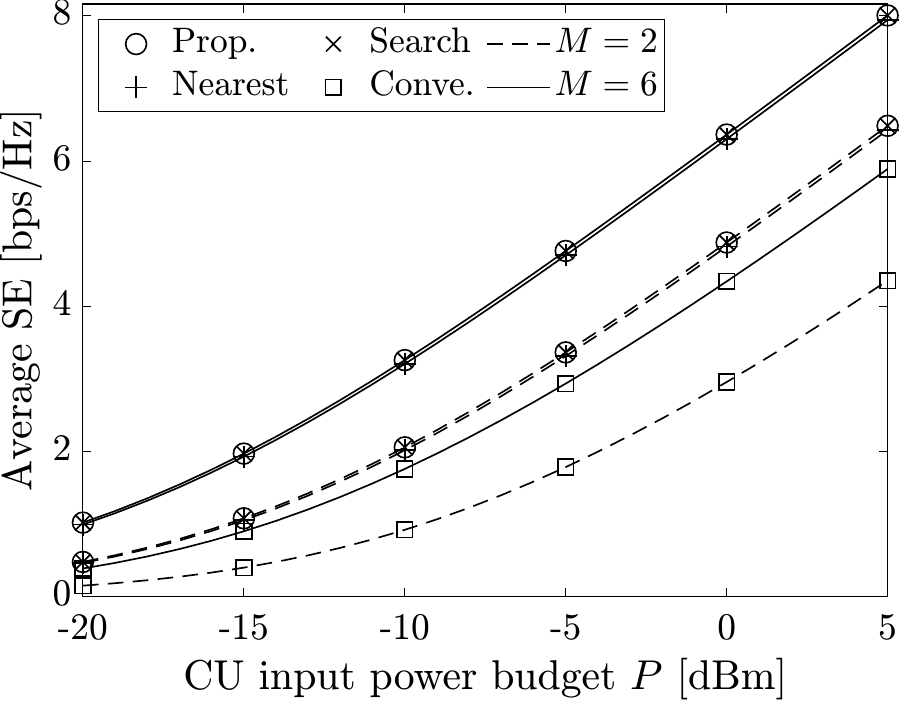}
    \caption{Illustration of average \ac{se} versus \ac{cu} input signal power budget for $M=2,6$.}
    \label{fig:fig3_se_versus_transmit_power}
\end{figure}
\begin{figure}[t]
    \centering
    \includegraphics[height=0.5\linewidth]{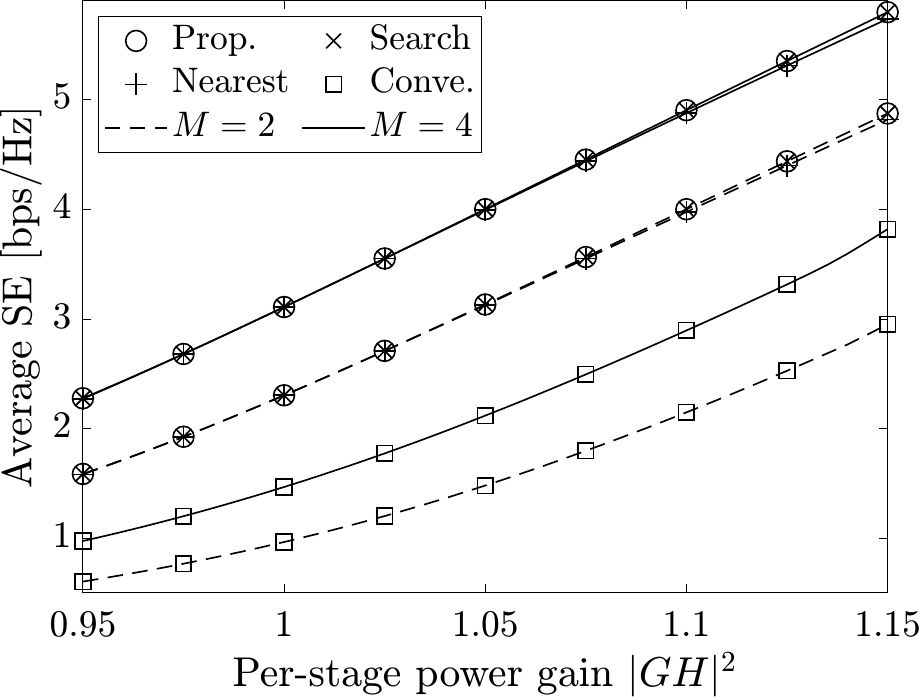}
    \caption{Illustration of average \ac{se} versus per-stage power gain $|GH|^2$ for $M=2, 4$.} 
    \label{fig:fig4_se_versus_q}
\end{figure}
Fig.~\ref{fig:fig3_se_versus_transmit_power} demonstrates the average \ac{se} versus the \ac{cu} input signal power budget for different numbers of \acp{pmf}.
In this figure, a single user is considered, and the optimal solution is obtained via Dinkelbach's method and \ac{mrt} detailed in Section \ref{sect:single_user_multiple_pmf}.
The optimality is verified by the ``Search'' baseline.
Consistent with the former figures, we can observe that the average \ac{se} increases with an increasing \ac{cu} input signal power budget.
As the number of \acp{pmf} increases, the achieved \ac{se} is boosted, owing to enhanced beamforming gain.
In addition, compared with the ``Conve.'' baseline, the distributed \acp{ru} of the \ac{rof-gpa} systems can reduce wireless propagation loss. 
Fig.~\ref{fig:fig4_se_versus_q} further demonstrates how the average \ac{se} scales with the per-stage power gain $|GH|^2$.
In Fig.~\ref{fig:fig4_se_versus_q}, we can observe that the \ac{se} increases with $|GH|^2$.
Additionally, the proposed method outperforms the ``Conve.'' baseline over the considered range of $|GH|^2$ and provides a small gain over ``Nearest'' when $|GH|^2\ne1$.
For $|GH|^2=1$, the proposed method and ``Nearest'' achieve nearly identical average \ac{se} values.

\begin{figure}[t]
    \centering
    \includegraphics[height=0.5\linewidth]{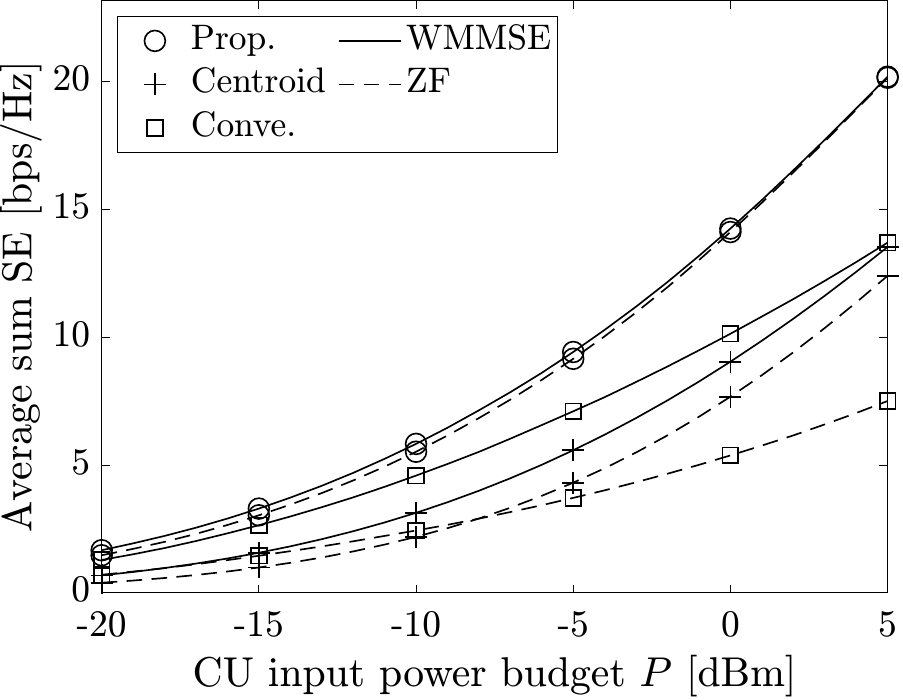}
    \caption{Illustration of average sum \ac{se} versus \ac{cu} input signal power budget for the multi-user case.} 
    \label{fig:fig5_multiuser_power}
\end{figure}
Fig.~\ref{fig:fig5_multiuser_power} investigates the average sum \ac{se} as a function of the \ac{cu} input signal power budget for $M=6$, where a multi-user case is considered and the \ac{wmmse}- and \ac{zf}-based approaches are tested. 
We note that, as multiple users are considered, instead of selecting the nearest \ac{ru}, the heuristic baseline uses centroid-based \ac{ru} selection, which is referred to as ``Centroid''.
Similar to the previous results, the \ac{se} increases with an increasing \ac{cu} input signal power budget.
The proposed methods outperform the ``Centroid'' baseline, demonstrating the benefit of jointly optimizing \ac{ru} selection and beamforming.
Moreover, the gap between the proposed \ac{wmmse} and \ac{zf} approaches becomes small for large $P$.
Lastly, a performance gain over the ``Conve.'' baseline is also observed, owing to the large-scale reconfigurability of the \ac{rof-gpa}.

\begin{figure}[t]
    \centering
    \includegraphics[height=0.5\linewidth]{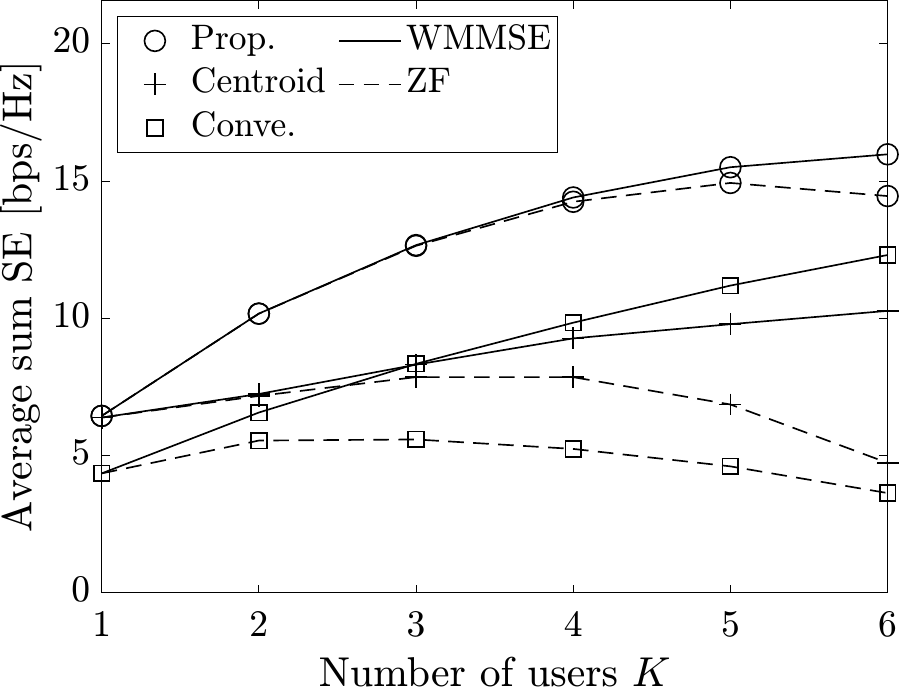}
    \caption{Illustration of average sum \ac{se} versus the number of users $K$.}
    \label{fig:fig7_multiuser_user_count}
\end{figure}
Fig.~\ref{fig:fig7_multiuser_user_count} investigates the average sum \ac{se} as a function of the number of users $K$ for $M=6$.
The sum \ac{se} achieved by the \ac{wmmse}-based approach increases with $K$, although the performance increment gradually diminishes.
Nevertheless, the sum \ac{se} achieved by the \ac{zf}-based approach initially increases and subsequently decreases for larger $K$.
The reason is that increasing $K$ imposes more interference-nulling constraints on \ac{zf}, leaving fewer spatial \acp{dof} for signal enhancement.
In contrast, the \ac{wmmse}-based method balances signal enhancement and interference suppression, thereby offering a performance gain over its \ac{zf} counterpart for large $K$.
Finally, a performance gain over the ``Conve.'' baseline is also observed.

\subsection{Evaluation of the Scalability of the Proposed Methods}
\begin{figure}[t]
    \centering
    \subfloat[Single-user case]{%
        \includegraphics[width=0.7\linewidth]{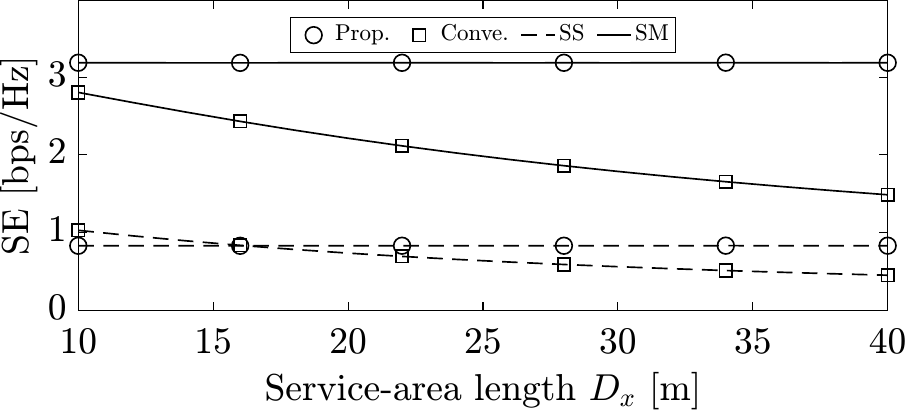}
        \label{fig:fig6_single_user}
    }
    \\
    \subfloat[Multi-user case]{%
        \includegraphics[width=0.7\linewidth]{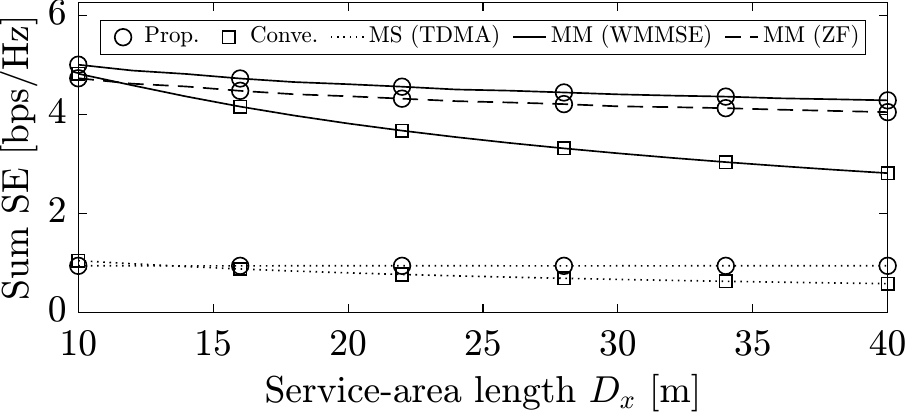}
        \label{fig:fig6_multiuser}
    }
    \caption{Illustration of the \ac{se} versus service-area length $D_x$. ``SS'' stands for single-user with single \ac{pmf}; ``SM'' stands for single-user with multiple \acp{pmf}; ``MS'' stands for multi-user with single \ac{pmf}; and ``MM'' stands for multi-user with multiple \acp{pmf}.}
    \label{fig:fig6_coverage_length}
\end{figure}
Fig.~\ref{fig:fig6_coverage_length} demonstrates the impact of service-area length on the \ac{se} for both single- and multiple-user cases.
In this figure, we set $|GH|^2=1$ to decouple the cascaded feeding-path gain and the selected \ac{ru}.
In addition, the \ac{ru} spacing is fixed at $\Delta_{\mathrm{ru}}=2~\mathrm{m}$, and the number of \acp{ru} increases with $D_x$ according to $N=1+D_x/\Delta_{\mathrm{ru}}$.
Each \ac{pmf} segment is $1~\mathrm{m}$ long, with $|H|=10^{-2.48/20}$ \cite{kong2026radio}, and $G$ remains fixed as $D_x$ varies.
As shown in Fig.~\ref{fig:fig6_coverage_length}(a), for both single- and multi-\ac{pmf} settings, the achieved \ac{se} of the \ac{rof-gpa} remains approximately unchanged \ac{wrt} the length of the service area, whereas that of the conventional antennas decreases as $D_x$ increases.
This is because, with fixed \ac{ru} spacing and $|GH|^2=1$, \ac{ru} selection maintains short free-space links as $D_x$ increases, while the feeding-path power gain remains unchanged.
In contrast, conventional antennas experience increasing free-space propagation distances as $D_x$ grows, leading to greater path loss.
Moreover, free-space path loss is larger at higher carrier frequencies, including those in the D-band considered in this paper.

Fig.~\ref{fig:fig6_coverage_length}(b) concerns the multi-user case.
We note that \ac{wmmse}-based beamforming is used for the ``Conve.'' baseline in the multi-\ac{pmf} setting.
In line with the finding in Fig.~\ref{fig:fig6_single_user}, the sum \ac{se} for the single-\ac{pmf} setting remains nearly unchanged as the service-area length $D_x$ increases.
However, for the multiple-\ac{pmf} settings, the sum \ac{se} decreases as $D_x$ increases, while both proposed methods outperform the conventional baseline for sufficiently large $D_x$.
The reason is that as $D_x$ increases, users become more spatially separated, making it more difficult for the shared set of selected \acp{ru} to maintain strong channels to all users.
Consequently, a slight sum \ac{se} degradation is seen.
In contrast, for the single-\ac{pmf} setting, the \ac{ru} selections for different users are decoupled by \ac{tdma}, so that its performance is nearly unaffected by increasing $D_x$.
Finally, the \ac{wmmse} approach outperforms the \ac{zf} counterpart in the considered setting, at the cost of higher computational complexity.

\section{Conclusions} \label{sect:conclusions}
This paper investigated \ac{rof-gpa} for high-frequency transmissions, accounting for the cascaded feeding-path gain and accumulated \ac{pa} noise.
Optimal solutions were obtained for the single-user cases and multi-user \ac{tdma} transmission to characterize the performance limits of the \ac{rof-gpa}, while \ac{wmmse}- and \ac{zf}-based methods were developed for multi-user transmission with multiple \acp{pmf}.
Our results demonstrated that: i)~in the considered high-frequency scenarios, \ac{rof-gpa} can outperform conventional \ac{mimo} with the same total output signal power; and ii)~as shown by numerical comparisons with the corresponding optimal solutions, simply selecting the \ac{ru} closest to the user achieves near-optimal performance for the single-user and \ac{tdma} cases considered, supporting low-complexity \ac{rof-gpa} implementations in practice.
Future work will investigate wideband \ac{ofdma} transmission by exploiting the capability of \ac{rof-gpa} to support high-frequency communications.

\appendices
\section{Proof for Lemma \ref{lemma:ss}}\label{appendix:lemma_1}
Applying $q\triangleq \left| GH \right|^2$ gives $\left| A_{n+1} \right|^2=q^2\left| A_n \right|^2$ and $\psi _{n+1}^{2}=\psi _{n}^{2}+\sigma ^2q^{2n}\left( 1+q \right)$.
For notational simplicity, we denote $\gamma^{(\mathrm{SS})}(n)$ and $\gamma^{(\mathrm{SS})}(n+1)$ by $\gamma^{(\mathrm{SS})}_{n}$ and $\gamma^{(\mathrm{SS})}_{n+1}$, respectively, in this appendix.
By considering the inequality $\gamma^{(\mathrm{SS})}_{n+1} \geq \gamma^{(\mathrm{SS})}_{n}$, we have 
\begin{align}
    \gamma _{n+1}^{(\mathrm{SS)}}\ge \gamma _{n}^{(\mathrm{SS)}} \Longleftrightarrow q^2d_{n}^{2}-d_{n+1}^{2}\ge \frac{\eta\sigma^2}{\sigma _{\mathrm{u}}^{2}}\left( 1+q \right), \notag
\end{align}
where $d_n \triangleq \|\mathbf{p}_n - \mathbf{r}\|$ is the Euclidean distance between the $n$-th \ac{ru} and the user.
Recall that $x_1$ and $\Delta_{\mathrm{ru}}$ are the $x$-coordinate of the first \ac{ru} and the inter-\ac{ru} spacing, and $\Delta_{yz}^2 =r_y^2 + d^2$.
To obtain the relationship regarding $n$, $d_n^2$ can be rewritten as:
\begin{align}
    d_n^2 = (x_1 +(n-1) \Delta_{\mathrm{ru}} - r_x)^2 + \Delta_{yz}^2.
\end{align}
Substituting $d_n^2$ into $\gamma _{n+1}^{(\mathrm{SS)}}\ge \gamma _{n}^{(\mathrm{SS)}}$ gives 
\begin{align}
    &f(n) \triangleq \left( q^2-1 \right) \left( \left( \left( n-1 \right) -\frac{r_x-x_1}{\Delta _{\mathrm{ru}}} \right) ^2+\frac{\Delta _{yz}^{2}}{\Delta_{\mathrm{ru}}^2} \right) \notag \\
    &\qquad -2\left( \left( n-1 \right) -\frac{r_x-x_1}{\Delta _{\mathrm{ru}}^{}} \right) -\frac{\eta \sigma^2\left( 1+q \right)}{\Delta _{\mathrm{ru}}^{2}\sigma _{\mathrm{u}}^{2}} - 1\ge 0, \notag 
\end{align}
where $\Delta_{\mathrm{ru}}^2 >0$ is used.
To determine the sign of $f(n)$, we first compute its roots over $\mathbb{R}$.
Define $I^{(\mathrm{SS)}}\triangleq q^2+\frac{\left( q^2-1 \right) \left( q+1 \right) \eta \sigma ^2}{\sigma _{\mathrm{u}}^{2}\Delta _{\mathrm{ru}}^{2}}-\frac{\left( q^2-1 \right)^2 \Delta_{yz}^{2}}{\Delta _{\mathrm{ru}}^{2}}$.
For $I^{\mathrm{(SS)}}>0$, the roots of the quadratic equation $f(n)=0$ are given by
\begin{align}
    \begin{cases}
	n_1=1+\frac{r_x-x_1}{\Delta _{\mathrm{ru}}}+\frac{1-\sqrt{I^{\left( \mathrm{SS} \right)}}}{q^2-1},\\
	n_2=1+\frac{r_x-x_1}{\Delta _{\mathrm{ru}}}+\frac{1+\sqrt{I^{\left( \mathrm{SS} \right)}}}{q^2-1}.\\
\end{cases}
\end{align}
Thus, inequality $f(n)\ge0$ can be rewritten as $(q^2-1)(n-n_1)(n-n_2)\ge0$.
\begin{figure}
    \centering
    \includegraphics[width=0.6\linewidth]{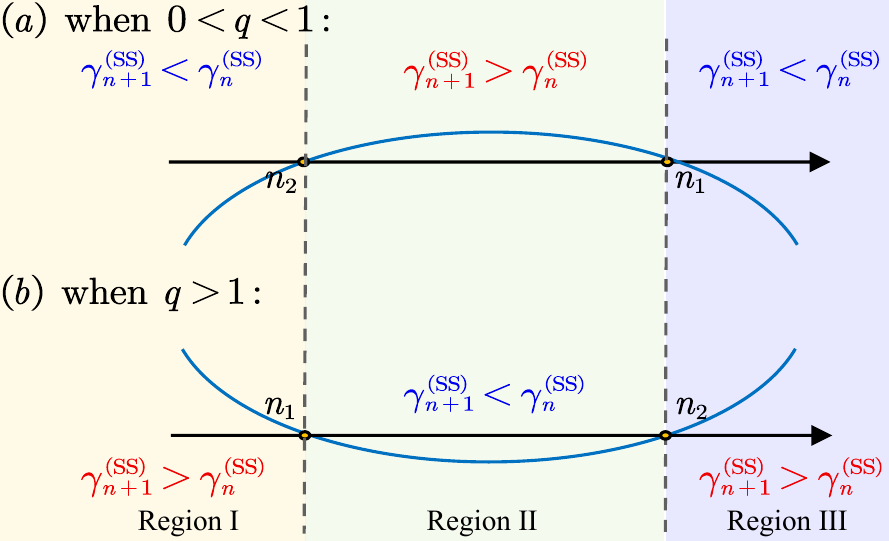}
    \caption{Illustration of the solution. 
    For $I^{(\mathrm{SS})}>0$, the roots satisfy $n_2<n_1$ when $0<q<1$ and $n_1<n_2$ when $q>1$.}
    \label{fig:illustration_of_solution}
\end{figure}
For $q>1$, we have $n_1 < n_2$. 
For feasible integer indices satisfying $n\le n_1$ or $n\ge n_2$, $f(n)\ge0$ and hence $\gamma_{n+1}^{(\mathrm{SS})}\ge\gamma_n^{(\mathrm{SS})}$, as illustrated in Fig.~\ref{fig:illustration_of_solution}(b).
Rounding $n_1$ upward and restricting the result to $\mathcal{N}$ yields the candidate \ac{ru} index $n_{\mathrm{c}}\triangleq \min \left\{ N,\max \left\{ 1,\left\lceil n_1\right\rceil \right\} \right\}$.
Since the \ac{snr} may increase again beyond $n_2$, the right endpoint $N$ is also included. 
Hence, an optimal \ac{ru} index is obtained by comparing the \acp{snr} at $n_{\mathrm c}$ and $N$.
When $0<q<1$, we have $n_2 < n_1$. 
As such, $f(n)\ge0$ holds between the two roots, as illustrated in Fig.~\ref{fig:illustration_of_solution}(a). Hence, an optimal RU index is obtained by comparing the \acp{snr} at $1$ and $n_{\mathrm c}$.
Finally, consider $I^{(\mathrm{SS})}\le0$, for which $f(n)$ does not change sign.
For $0<q<1$, $f(n)\le0$, so that the \ac{snr} is non-increasing and $n^\star=1$ is optimal. 
For $q>1$, $f(n)\ge0$, so that the \ac{snr} is non-decreasing and $n^\star=N$ is optimal.
The proof for the lemma is complete.

\section{Proof for Proposition \ref{prop:sm_dinkelbach}}
\label{appendix:prop}
To prove this proposition, we first establish the monotonicity and finite termination
of the iterations, and then prove global optimality and the accuracy guarantee.

Let $\beta^{(l-1)}={P\sum\nolimits_{m=1}^M S_{m,n_{m,\star}^{(l-1)}}}
/{(\sigma_{\mathrm{u}}^{2}+\sum\nolimits_{m=1}^M D_{m,n_{m,\star}^{(l-1)}})}$
be the value of the auxiliary variable at the $(l-1)$-th iteration, where $n_{m,\star}^{(l-1)}$ denotes the selected \ac{ru} index on the $m$-th \ac{pmf} at the $(l-1)$-th iteration.
Here, we add the index of iteration to distinguish the selected \ac{ru} indices across iterations.
Substituting $\beta^{(l-1)}$ into \eqref{eq:sm_dinkelbach_value_function} gives
\begin{align}
    &g(\beta^{(l-1)})= \notag\\
    &\sum\nolimits_{m=1}^M
    \max_{n_m\in\mathcal N}
    \left(
    PS_{m,n_m}-\beta^{(l-1)}D_{m,n_m}
    \right)
    -\beta^{(l-1)}\sigma_{\mathrm{u}}^2
    \notag\\
    &=\sum\nolimits_{m=1}^M
    \left(
    PS_{m,n_{m,\star}^{(l)}}
    -\beta^{(l-1)}D_{m,n_{m,\star}^{(l)}}
    \right)
    -\beta^{(l-1)}\sigma_{\mathrm{u}}^2
    \notag\\
    &\overset{(a)}{\ge}
    \sum\nolimits_{m=1}^M
    \left(
    PS_{m,n_{m,\star}^{(l-1)}}
    -\beta^{(l-1)}
    D_{m,n_{m,\star}^{(l-1)}}
    \right)
    -\beta^{(l-1)}\sigma_{\mathrm{u}}^2
    \notag\\
    &=P\sum\nolimits_{m=1}^M
    S_{m,n_{m,\star}^{(l-1)}}
    -
    \frac{
    P\sum\nolimits_{m=1}^M
    S_{m,n_{m,\star}^{(l-1)}}
    }{
    \sigma_{\mathrm{u}}^2+
    \sum\nolimits_{m=1}^M
    D_{m,n_{m,\star}^{(l-1)}}}
    \notag\\
    &\qquad\times
    \left(
    \sigma_{\mathrm{u}}^2+
    \sum\nolimits_{m=1}^M
    D_{m,n_{m,\star}^{(l-1)}}\right)=0, \notag
\end{align}
where step $(a)$ follows from the fact that the previous index $n_{m,\star}^{(l-1)}$ remains feasible for each $m$, while $n_{m,\star}^{(l)}$ maximizes the corresponding subproblem objective for the fixed parameter $\beta^{(l-1)}$.
Then, we verify that the nonnegativity of $g(\beta^{(l-1)})$ implies non-decreasing behavior in \ac{snr}.
At the $l$-th iteration, we have $\beta^{(l)}={P\sum\nolimits_{m=1}^M S_{m,n_{m,\star}^{(l)}}}/{(\sigma_{\mathrm{u}}^{2}+\sum\nolimits_{m=1}^M D_{m,n_{m,\star}^{(l)}})}$, where $n_{m,\star}^{(l)}$ solves \eqref{eq:sm_dinkelbach_ru_update} for $\beta^{(l-1)}$.
Via some straightforward algebraic manipulations, we reach
\begin{align}
    P\sum\nolimits_{m=1}^M S_{m,n_{m,\star}^{(l)}}= \beta^{(l)}\left(\sigma_{\mathrm{u}}^{2}+\sum\nolimits_{m=1}^M D_{m,n_{m,\star}^{(l)}}\right). \label{eq:appendix_prop_1}
\end{align}
Substituting \eqref{eq:appendix_prop_1} into $g(\beta^{(l-1)})$ yields:
\begin{align}
    g(\beta^{(l-1)})&=\left(\sigma_{\mathrm{u}}^{2}+\sum\nolimits_{m=1}^MD_{m,n_{m,\star}^{(l)}}\right)\left(\beta^{(l)}-\beta^{(l-1)}\right)\ge0, \label{eq:sm_dinkelbach_increase}
\end{align}
where the first factor is strictly positive, thereby leading to $\beta^{(l)}\ge\beta^{(l-1)}$.
Recall that $\beta$ equals the achieved \ac{snr}.
Thus, the \ac{snr} is non-decreasing when the auxiliary variable is updated over iterations.
If the exact stopping condition has not been met, then $g(\beta^{(l-1)})>0$, and
\eqref{eq:sm_dinkelbach_increase} implies $\beta^{(l)}>\beta^{(l-1)}$.
Since there are only $N^M$ feasible selection patterns, the iterates can take only finitely many distinct \ac{snr} values.
Thus, strict increases cannot continue indefinitely, and the exact stopping condition is reached after finitely many iterations.
When $g(\beta^{(l-1)})=0$, the definition of $g(\cdot)$ implies that every feasible selection pattern has an \ac{snr} no greater than $\beta^{(l-1)}$.
Meanwhile, \eqref{eq:sm_dinkelbach_increase} gives $\beta^{(l)}=\beta^{(l-1)}$.
Therefore, the selected pattern attains the globally optimal \ac{snr}.
In addition, as \ac{mrt} is optimal for the beamforming subproblem for every fixed selection pattern, the resulting joint solution is globally optimal.
Finally, evaluating the parametric objective at a globally optimal selection pattern, whose total noise power is at least $\sigma_{\mathrm{u}}^{2}$, gives $g(\beta^{(l-1)})\ge\sigma_{\mathrm{u}}^2(\beta^\star-\beta^{(l-1)})\ge \sigma_{\mathrm{u}}^2 (\beta^\star-\beta^{(l)})$.
Combining this inequality with the tolerance condition $g(\beta^{(l-1)})\le \epsilon\sigma_{\mathrm{u}}^{2}\beta^{(l)}$ yields \eqref{eq:sm_dinkelbach_guarantee}.
The proof for the proposition is complete.

\bibliographystyle{IEEEtran}
\bibliography{ref}
\end{document}